\documentclass[aps,pra,reprint,superscriptaddress,nobibnotes,floatfix,amsmath,amssymb]{revtex4-2}
\usepackage{graphicx}
\usepackage{iftex}
\ifPDFTeX
  \usepackage[T1]{fontenc}
  \usepackage{microtype}
\fi
\usepackage[hidelinks]{hyperref}
\hypersetup{pdftitle={Decoupled numerical modeling of cloud-to-crystal Doppler cooling in Paul traps},pdfauthor={Zhenkai Fu, Kento Taniguchi, Jiarui Liu, Jost Reelsen, Hartmut H\"affner}}

\begin{document}
\title{Decoupled numerical modeling of cloud-to-crystal Doppler cooling in Paul traps}
\author{Zhenkai Fu}
\email[Contact author: ]{eric722@uw.edu}
\affiliation{Department of Physics, University of Washington, Seattle, Washington 98195-1560, USA}
\author{Kento Taniguchi}
\author{Jiarui Liu}
\author{Jost Reelsen}
\affiliation{Department of Physics, University of California, Berkeley, California 94720, USA}
\author{Hartmut H\"affner}
\email[Contact author: ]{hhaeffner@berkeley.edu}
\affiliation{Department of Physics, University of California, Berkeley, California 94720, USA}

\begin{abstract}
Stable Coulomb crystals serve as a versatile platform across quantum computing, many-body physics, and precision metrology. In radio-frequency Paul traps, however, cooling hot clouds into crystals is impeded by competing heating processes and constraints on optical damping. We develop a general framework that separately analyzes each mechanism that alters the ions' motional energy during Doppler cooling. Based on this framework, we build a multistage protocol to select fixed laser settings under which hot ion clouds cool into crystals. Applying these methods to three ions in a surface Paul trap with restricted vertical optical access, we isolate how heating and cooling mechanisms vary across trap configurations and identify laser settings that cool the ions into a stable crystal. Together, this mechanism analysis and selection protocol provide a practical framework for diagnosing energy-transfer dynamics and optimizing cloud-to-crystal cooling.
\end{abstract}

\maketitle

\section{Introduction}\label{sec:introduction}%

Trapped-ion Coulomb crystals in radio-frequency (RF) Paul traps combine long internal coherence times and precise optical control with strong, long-range Coulomb interactions, enabling a broad range of fundamental studies and quantum technologies~\cite{Paul1990,Dubin1999,Leibfried2003,Thompson2015}. In these traps, superimposed RF and DC fields provide stable confinement, while segmented electrodes offer wide tunability of crystal geometry and motional spectra~\cite{Seidelin2006,Ayyadevara2026ThermalActivation,Ayyadevara2026octupolarchargeorders}. Within the resulting crystals, internal states encode qubits with long coherence times and Coulomb-coupled vibrational modes mediate laser-driven entangling gates; together with electrode-controlled ion transport, these capabilities enable scalable quantum computation and reconfigurable processors~\cite{Cirac1995,Sorensen1999,Haffner2008,Bruzewicz2019,Pino2021,Moses2023}. In larger crystals of tens to hundreds of ions, the resulting lattice structures and long-range spin interactions induced by collective phonons enable many-body quantum simulation~\cite{Porras2004,Blatt2012,Zhang2017,Monroe2021,Kiesenhofer2023,Guo2024}.

Realizing these applications requires laser cooling to form stable Coulomb crystals from hot, disordered clouds and to recrystallize crystals melted by heating or background collisions~\cite{Diedrich1987,Blumel1988,Leibfried2003,vanMourik2022}. In an RF Paul trap, however, the time-dependent confining potential allows close ion--ion encounters to transfer energy from the RF drive into the ions' motional degrees of freedom, producing RF heating that opposes cooling~\cite{Blumel1989RF,Drewsen1998Large,vanMourik2022}, while spontaneous-emission recoil further competes with weak damping~\cite{Wineland1979,Stenholm1986,Maitra2019}. At the same time, rapid RF micromotion of ions in hot clouds strongly modulates the Doppler shifts so that standard low-velocity and steady-state cooling models no longer apply~\cite{Stenholm1986,Cirac1994,Berkeland1998,Wesenberg2007,Janacek2018,Kato2023}, while multilevel dark states may further suppress the cooling rate~\cite{Berkeland2002,Lindvall2012}. Furthermore, specialized trap geometries including surface-electrode, cryogenic, cavity-integrated, and miniature three-dimensional traps~\cite{Chiaverini2005,Stick2006,Steiner2013,Ludlow2015,Pagano2018} restrict optical access, which may make it difficult to cool all motional modes efficiently~\cite{Wineland1979,Leibfried2003}. These competing effects motivate numerical studies to understand the cloud-to-crystal cooling dynamics and to identify fixed laser settings under which trapped ions reliably form a stable crystal.

To address these challenges, we build on the collision-based RF-heating study of van Mourik et al.~\cite{vanMourik2022} to develop a general framework that treats RF heating, optical cooling, and spontaneous emission as weak perturbations over short time intervals. This decoupling allows us to analyze how each mechanism alters the ions' motional energy and how these mechanisms depend on the trap configuration. Building on this analysis, we establish a multistage selection protocol that identifies laser parameters under which trapped ions reliably cool into a stable crystal without exhaustive full-dynamics simulations.

We apply this methodology to three $^{40}\mathrm{Ca}^{+}$ ions in a nearly rotationally symmetric surface-electrode Paul trap developed for rotational quantum control~\cite{Urban2019Rotor,Glikin2025Rotor,Tang2026OpticalRotor}. In small ion crystals, quantized collective rotations enable revival-based torque sensing, studies of rotational decoherence, and orientation-based quantum error correction~\cite{Stickler2018Nanorotors,Stickler2021,Albert2020MoleculeQEC,Glikin2025Rotor}; extending earlier two-ion rotors to a three-ion out-of-plane zigzag crystal provides access to molecule-like rotational states that support rotational error-correcting codes ~\cite{Albert2020MoleculeQEC}. In this surface trap, however, optical access from above is restricted to infrared light to suppress photoelectron-induced surface charging~\cite{Harlander2010Charging,Wang2011Charging}, constraining direct vertical cooling. In some experiments with this trap, we observed shorter ion lifetimes in the zigzag configuration than in the planar configuration. Motivated in part by this observation, we use the multistage protocol to identify viable cooling laser settings for the vertical zigzag crystal and compare how transitioning from a planar crystal parallel to the electrodes to the vertical zigzag configuration alters the underlying heating and cooling mechanisms.

The remainder of this paper is organized as follows. Section~\ref{sec:methods} formulates the general semiclassical model for $N$ trapped ions in an RF Paul trap and then specifies our three-ion surface-trap reference system. Section~\ref{sec:optimization} develops methods for evaluating the individual cooling and heating mechanisms, and Section~\ref{sec:laser-screening} presents a multistage workflow that combines directional optical-power screening with a simplified collision-driven simulation of cooling to select and rank laser settings. Section~\ref{sec:results} presents the laser-parameter selection results and their validation using full simulations, and then compares how the heating and cooling mechanisms vary with trap configuration. Section~\ref{sec:discussion} interprets the physical origins of the dependence on configuration and discusses the limitations of the current framework and directions for future work. Finally, Section~\ref{sec:conclusion} summarizes the findings and discusses the broader applicability of our methodology.

\section{Dynamics and semiclassical simulation of trapped ions}\label{sec:methods}

In this section, we describe the dynamics of $N$ ions confined in a radio-frequency (RF) Paul trap during Doppler cooling and identify the processes that can influence crystallization by changing their motional energy. Because the RF field can induce rapid micromotion even in an ordered crystal, we isolate the slower secular motion and monitor its energy to characterize cooling.

\subsection{Floquet definition of secular motion and secular energy}\label{sec:floquet}

To track cooling toward crystallization, we need to distinguish changes in motional excitation from periodic energy variations driven by the trap field. We therefore separate the ions' motion into fast micromotion driven by the radio-frequency (RF) field and slower secular motion governed by the cycle-averaged force ~\cite{Berkeland1998,vanMourik2022}. In a Paul trap, micromotion causes the instantaneous laboratory energy to oscillate rapidly over an RF cycle and remain substantial even in a cold, ordered crystal~\cite{vanMourik2022}, making it an unreliable measure of cooling progress. By contrast, at thermal equilibrium, higher ion temperatures correspond to larger fluctuations in the secular motion and hence a greater mean secular energy~\cite{Berkeland1998}. We therefore track secular energy as our measure of motional excitation throughout this cooling study.

When the DC potential couples two laboratory axes with different RF confinement, for example, through a cross term proportional to $xz$, the force along each axis depends on the ion's displacement along the other. In this case, independent first-order Mathieu corrections are insufficient to isolate the secular motion, so we use a Floquet transformation to provide a general treatment that applies to configurations with coupled axes. In this treatment, the laboratory motional state of ion $i$ has the form $\mathbf{u}_i = (\mathbf{r}_{i,\mathrm{lab}}, \mathbf{v}_{i,\mathrm{lab}}/\Omega_{\mathrm{RF}})^{\mathsf{T}}$, where $\Omega_{\mathrm{RF}}$ is the RF angular drive frequency. Under the linear trapping forces alone, this state evolves as $\mathbf{u}_i(t)=\boldsymbol{\Phi}(t)\mathbf{u}_i(0)$, with the propagator $\boldsymbol{\Phi}(t) = \mathbf{P}(t)e^{\mathbf{B}t}$, where $\mathbf{P}(t)$ is periodic with the RF drive and the constant matrix $\mathbf{B}$ generates the evolution in the transformed coordinates. Landa et al.~\cite{Landa2012Mathieu} introduce the transformed coordinates $\mathbf{s}_i = \mathbf{P}^{-1}(t)\mathbf{u}_i$ to describe the secular motional state.

To construct $\mathbf P(t)$ numerically, we retain only the linear RF and DC trapping forces in the equations of motion based on the quadratic trap potential that we introduce below in Sec.~\ref{sec:external}. Subsequently, we numerically integrate the resulting single-ion equations over one RF period $T_{\mathrm{RF}}$ to obtain the propagator $\boldsymbol{\Phi}(t)$, starting from $\boldsymbol{\Phi}(0)=\mathbf I_6$. We then calculate $\mathbf B=\log[\boldsymbol{\Phi}(T_{\mathrm{RF}})]/T_{\mathrm{RF}}$. Using $\mathbf B$, we factor out the secular evolution to obtain $\mathbf P(t)=\boldsymbol{\Phi}(t)e^{-\mathbf B t}$ at $2{,}048$ equally spaced times over one RF period. To express the position block in terms of the RF phase $\theta=\Omega_{\mathrm{RF}}t$, we define $\mathbf P_r(\theta)$ as the first three rows of $\mathbf P(\theta/\Omega_{\mathrm{RF}})$. Since $\mathbf P_r(\theta)$ is $2\pi$-periodic in $\theta$, it admits the Fourier representation

\begin{equation}
\mathbf P_r(\theta)
= \mathbf C_0 + \sum_{n\ne 0}\mathbf C_n e^{in\theta},
\end{equation}
where
\begin{equation}
\mathbf C_n
= \frac{1}{2\pi}\int_0^{2\pi}
\mathbf P_r(\phi)e^{-in\phi}\,d\phi.
\end{equation}
We decompose the laboratory position as $\mathbf r_{i,\mathrm{lab}}=\mathbf r_{i,\mathrm{sec}}+\mathbf r_{i,\mathrm{micro}}$. The phase-averaged map $\mathbf C_0$ gives the secular position, and the phase-dependent remainder gives the micromotion displacement,

\begin{equation}
\begin{aligned}
\mathbf r_{i,\mathrm{sec}}
&=\mathbf C_0\mathbf s_i,\\
\mathbf r_{i,\mathrm{micro}}
&=\left[\mathbf P_r(\theta)-\mathbf C_0\right]\mathbf s_i .
\end{aligned}
\label{eq:floquet_position_split}
\end{equation}
For $n=0$, the exponential factor in the integral is unity, so $\mathbf C_0$ is the RF-phase average of $\mathbf P_r(\theta)$.

We define the secular velocity as the time derivative of the secular position in Eq.~\eqref{eq:floquet_position_split}. Because the zero-harmonic coefficient $\mathbf C_0$ is time independent, the secular velocity in laboratory coordinates is $\mathbf v_{i,\mathrm{sec}}=\mathbf C_0\dot{\mathbf s}_i$.  We obtain the micromotion velocity from $\mathbf v_{i,\mathrm{micro}}=\mathbf v_{i,\mathrm{lab}}-\mathbf v_{i,\mathrm{sec}}$.

To define secular energy, we start with the Floquet Hamiltonian framework of Landa et al.~\cite{Landa2012Mathieu}, which provides a time-independent quadratic Hamiltonian $H'$ that describes a conserved energy comprising kinetic and trapping potential contributions for non-interacting particles. For $N$ Coulomb-interacting ions, the total secular energy additionally requires a secular Coulomb contribution. Following the prescription of van Mourik et al., we evaluate this contribution using the distance $\lvert\mathbf{r}_{i,\mathrm{sec}}-\mathbf{r}_{j,\mathrm{sec}}\rvert$ between the secular positions of ions $i$ and $j$ \cite{vanMourik2022}. The resulting secular energy is defined as
\begin{equation}
E_{\mathrm{sec}}(t)
=
\sum_i H'\!\left(\mathbf s_i(t)\right)
+
\sum_{i<j}
\frac{e^2}
{4\pi\epsilon_0
\left|\mathbf r_{i,\mathrm{sec}}(t)
-\mathbf r_{j,\mathrm{sec}}(t)\right|}.
\label{eq:secular_energy}
\end{equation}
Here $H'(\mathbf{s}_i)$ is the sum of the secular kinetic and trapping potential energies of ion $i$, which we express in SI units to match the Coulomb potential energy, whereas Landa et al.~\cite{Landa2012Mathieu} use dimensionless units. Further, $e$ is the elementary charge and $\epsilon_0$ is the vacuum permittivity. To characterize motional excitation above the static crystal equilibrium energy $E_{\mathrm{eq}}$, we define the secular excess energy $E_{\mathrm{exc}}(t) \equiv E_{\mathrm{sec}}(t) - E_{\mathrm{eq}}$. Throughout the remainder of this paper, we refer to $E_{\mathrm{exc}}$ simply as the secular energy, denote it by $E$ as an energy argument or scaling variable, and report energy values in Kelvin-equivalent units using $2E_{\mathrm{exc}}/(3k_{\mathrm{B}})$.

To test whether the Floquet secular positions capture the slow ion motion, we compare them with laboratory-frame positions processed with a low-pass filter for 21 three-ion trajectories. We use three trajectories for each of seven conditions, with two initial energies in each of the planar and zigzag traps of our reference system (Sec.~\ref{sec:setup}) and three initial energies in a separate trap with mixed-axis confinement. We use an eighth-order Butterworth filter and apply it with SciPy's zero-phase filtering routine \texttt{sosfiltfilt}~\cite{Virtanen2020SciPy} to suppress the fast RF oscillations without shifting the filtered motion in time.  For each trajectory, we compute the root-mean-square (RMS) difference over all ions, principal motional axes, and time samples, excluding the first and last $5\,\mu\mathrm{s}$ to reduce edge effects. We repeat the comparison at several cutoff frequencies between the dominant secular frequencies and the RF drive frequency. The maximum RMS difference across trajectories ranges from $0.319$ to $6.98\,\mathrm{nm}$ across the cutoffs tested. In all cases, the RMS difference remains below $1.33\%$ of the RMS amplitude of the filtered motion about its time-averaged position.

We then verify the definition of the secular Coulomb potential energy in Eq.~\eqref{eq:secular_energy}. Because micromotion changes the ion separations, we compare this value with the Coulomb energy averaged over the RF phase at the same slow motional state. To make this comparison, we hold the Floquet coordinates $\mathbf{s}_i$ of all ions fixed and vary only the RF phase. At each of the 64 equally spaced phases $\theta_k$ over one RF cycle, we use the Floquet transformation to compute the pair separations $\lvert\mathbf{P}_r(\theta_k)(\mathbf{s}_i-\mathbf{s}_j)\rvert$ and sum over all pairwise Coulomb energies. Averaging these sums gives the reference value $\overline{U}_C$. We repeat the comparison at every tenth saved state of the same 21 three-ion trajectories, including the final state and the state of minimum pair separation in each trajectory. Across these sampled states, the largest relative difference, $\lvert U_C(\{\mathbf{r}_{i,\mathrm{sec}}\})-\overline{U}_C\rvert/\overline{U}_C$, is $0.245\%$. This close agreement confirms that evaluating the Coulomb interaction at the secular positions accurately reproduces the interaction energy averaged over the RF phase, supporting the secular-energy definition in Eq.~\eqref{eq:secular_energy}.

\subsection{Laser-free motional dynamics and RF heating}\label{sec:external}

To characterize multi-ion motion in a Paul trap at a specified initial secular energy (Sec.~\ref{sec:floquet}) and determine how the RF drive changes it, we consider the laser-free dynamics. In our reference system, the single-ion secular energy spacings correspond to $\hbar\omega_\alpha/k_{\mathrm B}=27$--$60\,\mu\mathrm{K}$, well below the Doppler temperature of approximately $0.5\,\mathrm{mK}$. We therefore treat the external motion classically throughout the energy range considered here~\cite{vanMourik2022,MorigiEschner2001}.

To simulate the classical motional dynamics, we incorporate the trap geometry through a local quadratic expansion of the RF and DC potentials about the RF null. The RF oscillation is resolved explicitly during trajectory propagation, retaining the associated micromotion. The external potential also includes a Coulomb interaction term for the electrostatic repulsion between ions. Their total external potential energy is
\begin{equation}
\begin{aligned}
U_{\mathrm{ext}}(\{\mathbf r_i\},t)
={}&
\frac{m}{2}\sum_{i=1}^{N}
\mathbf r_i^{\mathsf T}
\left[
\mathbf K_{\mathrm{DC}}
+\mathbf K_{\mathrm{RF}}\cos(\Omega_{\mathrm{RF}}t)
\right]\mathbf r_i
\\
&+
\frac{e^2}{4\pi\epsilon_0}
\sum_{i<j}
\frac{1}{|\mathbf r_i-\mathbf r_j|}.
\end{aligned}
\label{eq:full_external_potential}
\end{equation}

The equation of motion for ion $i$ in the system is
\begin{equation}
\begin{aligned}
m\ddot{\mathbf r}_i
={}&-\nabla_i U_{\mathrm{ext}}(\{\mathbf r_j\},t),
\end{aligned}
\label{eq:no-cooling_force}
\end{equation}
where $m$ is the ion mass, $\mathbf r_i$ is the position of ion $i$,
and $\mathbf K_{\mathrm{DC}}$ and $\mathbf K_{\mathrm{RF}}$ are
the static and oscillating curvature matrices, which depend on the choice of trap parameters and encode the confinement and anisotropy. A related treatment of confinement is used in classical trapped-ion trajectory simulations such as those of Fallek et al.~\cite{Fallek2024}.

To calculate the laser-free barycentric motion of the system with known initial energies, we integrate the classical equations of motion in Eq.~\eqref{eq:no-cooling_force} using a velocity-Verlet scheme~\cite{Swope1982VelocityVerlet}, which applies directly because the laser-free forces depend only on the ions' positions and time. In this scheme, at each step, velocities are advanced by half a step, positions are updated over the full step, and then the velocity update is completed using the forces evaluated at the new positions and time. Because the scheme reuses the force evaluated at the end of each step, it requires only one new force evaluation per step after initialization, compared with four for classical fourth-order Runge–Kutta, thereby reducing computational cost.

We integrate the motion in intervals of $\Delta t=0.1\,\mathrm{ns}$, about $1/404$ of the $40.4\,\mathrm{ns}$ RF period in our reference system. To resolve the rapid dynamics caused by close ion--ion encounters, at each update, we take the time remaining in the current interval as the proposed step $\Delta t$. For every ion pair, we require that the estimated relative displacement $v_{ij}\Delta t$ be at most $8\%$ of the current separation $r_{ij}$ and that $\Delta t$ be at most $5\%$ of the local Coulomb timescale $\tau_{ij}=\sqrt{4\pi\epsilon_0 m r_{ij}^{3}/e^{2}}$, where $v_{ij}$ is the relative speed between two ions $i$ and $j$, and $\tau_{ij}$ estimates how quickly Coulomb repulsion can change their separation by a distance comparable to $r_{ij}$~\cite{Sillitoe2017VariableTimeStep}. If any pair violates either condition, we shorten $\Delta t$ to the largest value that satisfies both conditions for all ion pairs.

The Coulomb potential is evaluated from the instantaneous ion positions, retaining the nonlinear coupling between the ions' motions. In the presence of the RF drive, this nonlinear coupling also provides a mechanism for energy exchange. When two ions approach one another, their mutual repulsion deflects their trajectories in the oscillating trapping field, allowing energy transfer from the RF field to their secular motion~\cite{vanMourik2022}. Because these energy transfers produce net heating on average, the process is generally referred to as RF heating~\cite{Blumel1989RF,Drewsen1998Large,vanMourik2022}. Van Mourik \textit{et al.}~\cite{vanMourik2022} described RF heating as a sequence of discrete changes in secular energy during close ion--ion encounters. In Sec.~\ref{sec:rf-heating}, we test the applicability of this collision-based description to more general regimes involving higher secular energies, different trap configurations, and larger ion numbers.

\subsection{Internal-state dynamics and Doppler cooling}\label{sec:internal}

To calculate the optical force and spontaneous-emission rates that govern laser cooling and recoil heating, we model the open quantum evolution of each ion's internal multilevel structure in the presence of the cooling and repumping laser fields. The specific eight-level $^{40}\mathrm{Ca}^{+}$ manifold and optical beam geometry used in our simulations are detailed in Sec.~\ref{sec:setup}.

We simulate the internal-state dynamics using the quantum-jump trajectory method~\cite{Dalibard1992}. This method treats spontaneous emission with the Born--Markov approximation, assuming weak coupling to the electromagnetic vacuum and a reservoir correlation time short compared with the internal-state dynamics. The resulting Lindblad evolution can be represented by quantum trajectories conditioned on simulated photon-emission records~\cite{Dalibard1992,PlenioKnight1998}. Between jumps, the unnormalized internal state evolves under the condition that no photon has been emitted according to

\begin{equation}
i\hbar\frac{\mathrm{d}}{\mathrm{d}t}|\psi_i\rangle
= \left[H_i\!\left(\mathbf{r}_i(t)\right) - \frac{i\hbar}{2}\sum_{\mu}J_{\mu}^{\dagger}J_{\mu}\right]|\psi_i\rangle ,
\label{eq:reference_internal_dynamics}
\end{equation}

where $H_i$ is the ion's internal Hamiltonian, including the Zeeman energy levels and the local electric-dipole couplings to the lasers, and $J_\mu$ is the jump operator along a dipole-allowed decay channel. Emission times are sampled from the decay of the joint no-emission survival probability.

Along the laboratory-frame trajectory $\mathbf{r}_i(t)$, the internal Hamiltonian $H_i(t)$ depends on the position-dependent Rabi frequencies and Doppler-shifted detunings of the lasers~\cite{Leibfried2003}. For laser $\ell$ with wavevector $\mathbf{k}_\ell$, these parameters are given by:
\begin{equation}
\begin{aligned}
\Delta_{\ell i}^{\mathrm{eff}}(t)
&=\Delta_\ell-\mathbf k_\ell\cdot\mathbf v_{i,\mathrm{lab}}(t),\\
\Omega_{\ell i}^{\mathrm{eff}}(t) &= \Omega_{\ell,0}\exp\!\left[-\frac{\lvert\mathbf{k}_\ell\times\mathbf{r}_i(t)\rvert^2}{w_\ell^2\lvert\mathbf{k}_\ell\rvert^2}\right],
\end{aligned}
\label{eq:effective_laser_parameters}
\end{equation}
where $\Delta_\ell$ is the laboratory-frame detuning of laser $\ell$ (negative for red detuning), $w_\ell$ is the beam waist, and $\Omega_{\ell,0}$ is the on-axis Rabi frequency.

A spontaneous emission event occurs when the joint no-emission probability for $N$ ions $\prod_{i=1}^{N}\langle\psi_i|\psi_i\rangle$ first falls to a threshold drawn uniformly from $[0,1)$ at the start of each no-emission interval. When such an event occurs, we select the emitting ion and decay channel in proportion to their instantaneous decay rates. Then, we apply the selected jump operator and normalize the resulting state to leave the ion in the corresponding Zeeman sublevel.

Each photon absorbed from a laser transfers momentum to the ion along the laser's propagation direction. Given the laser-ion interaction Hamiltonian $H_{\mathrm{int},i}$, the expected optical force on ion $i$ can be obtained using the Ehrenfest force~\cite{GordonAshkin1980}
\begin{equation}
\mathbf{F}_{\mathrm{opt},i}(t)
= -\frac{
\langle\psi_i(t)|
\nabla_{\mathbf{r}_i}H_{\mathrm{int},i}(\mathbf{r}_i,t)
|\psi_i(t)\rangle
}{
\langle\psi_i(t)|\psi_i(t)\rangle
},
\label{eq:optical-force}
\end{equation}
where $|\psi_i(t)\rangle$ is the instantaneous internal state of ion $i$.

For a trapped two-level ion whose internal state follows the instantaneous Doppler shift immediately, a red-detuned beam is closer to resonance when the ion moves against the beam than when it moves at the same speed along it. Absorption is therefore more frequent during the half-cycle in which radiation pressure opposes the motion, so the laser exerts a damping force on the ion and extracts energy from its motion~\cite{Wesenberg2007}.

In multilevel ions driven by multiple lasers, such as $\Lambda$-type cooling and repumping schemes, the optical fields can prepare coherent superpositions of long-lived lower sublevels near two-photon resonance, where destructive interference suppresses excitation and photon scattering through electromagnetically induced transparency (EIT)~\cite{Rossnagel2015}. Such dark resonances are particularly difficult to avoid when multiple beams contribute to Doppler cooling along different directions, because distinct Doppler shifts can equalize their rest-frame detunings at specific velocities even when their laboratory-frame detunings differ. In addition to EIT, the internal state takes a finite time to respond to changes in detuning~\cite{Janacek2018}. When Doppler shifts vary on a comparable timescale, as occurs during RF micromotion, the optical force depends on the ion's recent motion. Together, these effects can modify the velocity dependence of the optical force and alter the net optical power, requiring evaluation of the full multilevel internal response along the ions' trajectories. We quantify the effect of the finite response time in Sec.~\ref{sec:power-correction}.

Each spontaneous-emission event changes the momentum of the emitting ion according to $\mathbf{p}_i\longrightarrow\mathbf{p}_i-\hbar k_\mu\hat{\mathbf{n}}$, where $\mathbf{p}_i$ is the momentum of ion $i$, $k_\mu$ is the wavenumber of the photon emitted in decay channel $\mu$, and $\hat{\mathbf{n}}$ is the unit vector along the photon's propagation direction. In the simulation, we assume isotropic emission and sample $\hat{\mathbf{n}}$ uniformly over the unit sphere. Averaging over emission directions gives zero mean momentum transfer and a mean kinetic-energy increase of $(\hbar k_\mu)^2/(2m)$ per emission on channel $\mu$.

\subsection{Full coupled semiclassical simulation}\label{sec:full-simulation}

In the full semiclassical simulation, we couple the classical motion of the $N$ ions to the open quantum dynamics of their internal states during Doppler cooling. This simulation generates realizations that approximate the experiment and allow us to evaluate the reduced models described below.

When the lasers are on, the classical motion and internal wavefunctions are propagated simultaneously and are coupled through the velocity and position dependence of the internal Hamiltonian arising from the Doppler detuning and the Gaussian laser profile mentioned in Sec.~\ref{sec:internal}. At each time step $dt$, the internal Hamiltonian is evaluated at the current barycentric state (velocity and position), which affects the internal-state evolution. In turn, the evolving internal state determines the optical force through Eq.~\eqref{eq:optical-force}, which enters the equation of motion for barycentric motion:
\begin{equation}
\begin{aligned}
m\ddot{\mathbf r}_i
={}&-\nabla_i U_{\mathrm{ext}}(\{\mathbf r_j\},t)
+\mathbf F_{\mathrm{opt},i}.
\end{aligned}
\label{eq:potential force}
\end{equation}
Spontaneous emission causes a momentum kick with $k_\mu$ and direction $\hat{\mathbf n}$ determined by the specific transition channel, giving $\mathbf p_i\longrightarrow
\mathbf p_i-\hbar k_\mu\hat{\mathbf n}$. The combined effects of the potential and optical interactions change the ion's momentum and hence its subsequent external and internal evolution. Each ion's internal state is treated independently. The internal states are coupled indirectly through the effects of Coulomb repulsion on the external motion.

We integrate the coupled internal and motional dynamics with the Tsit5 solver~\cite{Tsitouras2011}, using QuantumOptics.jl~\cite{Kramer2018QuantumOptics} to propagate the internal state and continuous event detection to locate spontaneous emissions. For the three-ion $^{40}\mathrm{Ca}^{+}$ reference system specified in Sec.~\ref{sec:setup}, we resolve both the RF motion and the internal-state dynamics using a fixed base step of $0.1\,\mathrm{ns}$, much shorter than the $40.4\,\mathrm{ns}$ RF period and the $6.9\,\mathrm{ns}$ lifetime of the $4P_{1/2}$ state. To check the numerical accuracy of this choice, we repeated a $20\,\mu\mathrm{s}$ simulation with the same random seed and halved the integration step from $0.1$ to $0.05\,\mathrm{ns}$. The relative $L_2$ differences between the two trajectories were $3.60\times10^{-10}$ for position and $3.91\times10^{-10}$ for velocity.

Resolving both the internal dynamics and the RF motion at this time resolution is computationally demanding. For this system, a single trajectory covering $200\,\mathrm{ms}$ of laser cooling takes $3.08\,\mathrm{h}$ on one CPU core of the University of Washington's Hyak cluster. Therefore, making a broad search over laser parameters by repeating this calculation for an ensemble of trajectories at each laser setting is impractical. In addition, although individual energy-transfer mechanisms can be investigated by varying their strengths in full simulations, doing so also changes the subsequent ion motion, making it difficult to compare their contributions under identical motional conditions.

\subsection{Reference system: Three \texorpdfstring{$^{40}\mathrm{Ca}^{+}$}{40Ca+} ions in a surface Paul trap}\label{sec:setup}

\begin{figure*}[tp]\centering
\includegraphics[width=.98\linewidth]{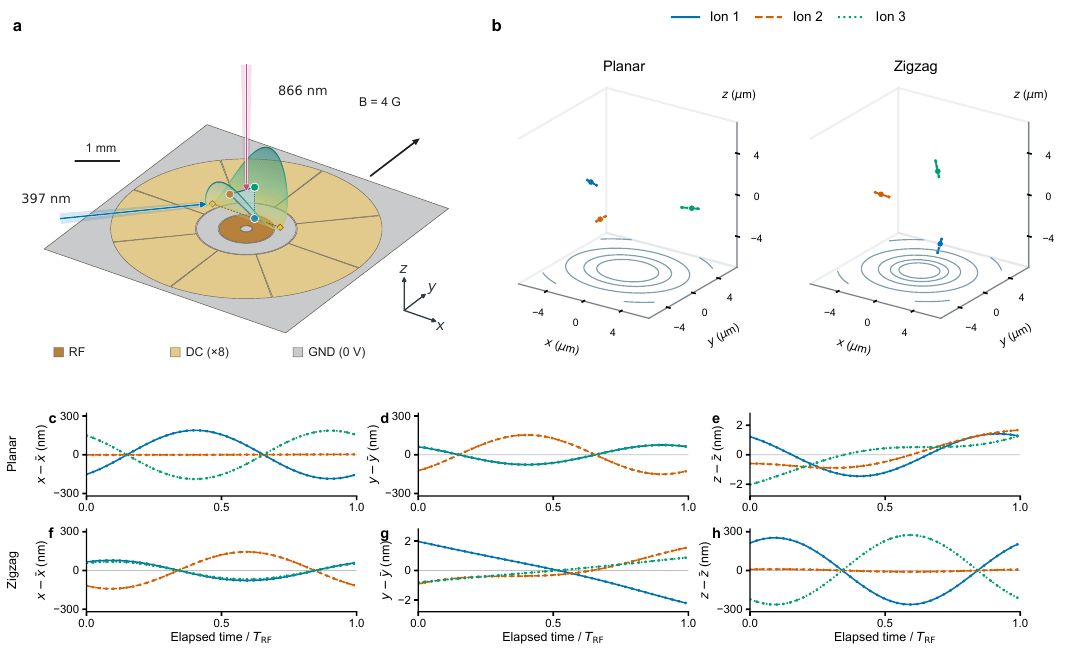}
\caption{Surface Paul trap and equilibrium trajectories of three $^{40}\mathrm{Ca}^{+}$ ions. (a) Electrode layout, optical geometry, and schematic confinement of the three-ion $xz$ zigzag crystal (crystal and pinning potential not to scale). The trap comprises a central disk, two concentric rings, eight outer DC electrodes, and an outer ground plane; all gray regions are held at ground ($0\,\mathrm{V}$). The middle annulus (brown) carries the $24.74\text{-MHz}$, $50\text{-V}$-peak RF drive together with the DC bias $V_{\mathrm{DC}}$, while the eight outer DC electrodes generate the azimuthal pinning quadrupole (shaded green surface, with the dashed line and diamonds marking the preferred $xy$ pinning axis). The $397\text{-nm}$ cooling beam propagates in the electrode plane along the $xy$ bisector, the $866\text{-nm}$ repump beam propagates along $z$ normal to the surface, and the arrow indicates the $4\text{-G}$ magnetic field. (b) Equilibrium positions of the planar ($xy$, $V_{\mathrm{DC}}=0\,\mathrm{V}$) and zigzag ($xz$, $V_{\mathrm{DC}}=1\,\mathrm{V}$) crystals above projected $xy$-plane equipotential contours of the effective trap potential; arrows show each ion's RF micromotion direction. (c)--(e) Equilibrium laboratory-frame displacements of each planar ion from its mean position along $x$, $y$, and $z$ over one RF period $T_{\mathrm{RF}}$. (f)--(h) Corresponding zigzag displacements. Colors and line styles identify the ions across (b)--(h); vertical scales differ among coordinates.}\label{fig:trap-geometry}
\end{figure*}

To apply and validate the general framework developed in Secs.~\ref{sec:floquet}--\ref{sec:full-simulation}, we consider three $^{40}\mathrm{Ca}^{+}$ ions in a surface-electrode Paul trap developed for rotational quantum optics~\cite{Urban2019Rotor,Glikin2025Rotor}. We choose two sets of trapping parameters corresponding to a planar triangular configuration and a vertical zigzag configuration of the ions. As shown in Fig.~\ref{fig:trap-geometry}(a), the trap consists of a central disk electrode and two concentric rings surrounded by eight outer DC control electrodes. Figure~\ref{fig:trap-geometry}(a) also depicts the three-ion $xz$ zigzag crystal together with the orientation of the $4\,\mathrm{G}$ magnetic field, the in-plane $397\text{-nm}$ cooling beam, and the vertically propagating $866\text{-nm}$ repump beam.

 To generate the trapping potential, the second circular electrode is driven at $24.74\,\mathrm{MHz}$ with a peak RF voltage of $50\,\mathrm{V}$. The resulting RF pseudopotential has a single minimum above the electrode surface. Near this minimum, it is approximately harmonic and rotationally symmetric about the surface normal ($z$ axis), with equal curvature along $x$ and $y$ and greater curvature along $z$~\cite{Urban2019Rotor}. Voltages applied to the eight outer control electrodes can generate a pinning quadrupole [illustrated schematically in Fig.~\ref{fig:trap-geometry}(a)] that selects a preferred axis in the $xy$ plane. During Doppler cooling, we hold this quadrupole static, applying a potential proportional to $x^2-y^2$ with an electrode-voltage amplitude of $V_{\mathrm{pin}}=10\,\mathrm{V}$.

With the RF amplitude and the pinning quadrupole fixed, we vary the DC bias $V_{\mathrm{DC}}$ to change the crystal geometry. This bias is a DC offset superimposed on the RF drive applied to the second circular electrode in Fig.~\ref{fig:trap-geometry}(a)~\cite{Glikin2023Thesis}. The resulting potential term is proportional to $V_{\mathrm{DC}}(x^2+y^2-2z^2)$, so increasing $V_{\mathrm{DC}}$ strengthens confinement in the $xy$ plane and weakens it along $z$. In the harmonic secular approximation, forming a three-ion zigzag crystal in the $xz$ plane requires $y$ to be the strongest confinement axis and the angular secular frequencies ($\omega_\alpha = 2\pi f_\alpha$) along the two weaker axes to satisfy $\omega_x^2/\omega_z^2 < 12/5$, where $\omega_z < \omega_x < \omega_y$~\cite{Fishman2008Zigzag}.  Raising the bias to $V_{\mathrm{DC}}=1\,\mathrm{V}$ yields nominal single-ion secular frequencies $(f_x,f_y,f_z)=(0.866,0.954,0.832)\,\mathrm{MHz}$, corresponding to a squared frequency ratio of $\omega_x^2/\omega_z^2 \approx 1.08$. Here, confinement is strongest along $y$, and the similar values of $f_x$ and $f_z$ give nearly circular equipotential contours in the $xz$ plane that are slightly elongated along $z$. Once sufficiently cooled, the ions form the $xz$ zigzag crystal shown on the right in Fig.~\ref{fig:trap-geometry}(b), where arrows indicate the direction of each ion's RF micromotion. By contrast, at $V_{\mathrm{DC}}=0\,\mathrm{V}$, the nominal secular frequencies are $(f_x,f_y,f_z)=(0.558,0.687,1.252)\,\mathrm{MHz}$, and confinement is strongest along $z$ with elliptical equipotential contours in the $xy$ plane, where the cooled ions form the planar crystal shown on the left in Fig.~\ref{fig:trap-geometry}(b).

Figures~\ref{fig:trap-geometry}(c)--(h) compare the equilibrium RF micromotion of these two crystals, showing each ion's laboratory-frame displacement from its mean position along $x$, $y$, and $z$ over one RF period $T_{\mathrm{RF}}$ for the planar crystal in panels (c)--(e) and the zigzag crystal in panels (f)--(h). In the planar crystal, all three ions lie in the $z=0$ RF-null plane, so their RF motion occurs primarily in the $xy$ plane while vertical displacements along $z$ remain below $2\,\mathrm{nm}$ in Fig.~\ref{fig:trap-geometry}(e). In the zigzag crystal, buckling into the $xz$ plane reduces displacements along $y$ to a few nanometers in Fig.~\ref{fig:trap-geometry}(g), whereas displacing the two outer ions out of the $z=0$ plane introduces vertical micromotion along $z$ with an amplitude exceeding $250\,\mathrm{nm}$ in Fig.~\ref{fig:trap-geometry}(h).

\begin{figure}[!htbp] \centering \includegraphics[width=\linewidth]{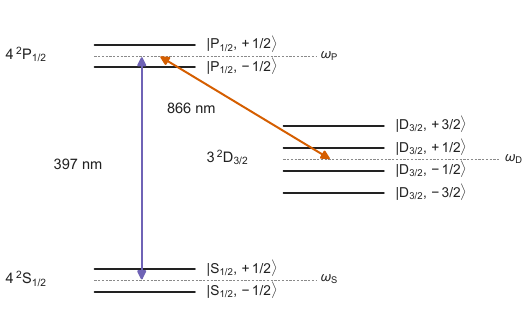} \caption{Eight-level internal energy structure of $^{40}\mathrm{Ca}^{+}$ in a $4\text{-G}$ magnetic field (not to scale). Solid horizontal lines show the eight Zeeman sublevels of $4^{2}S_{1/2}$, $4^{2}P_{1/2}$, and $3^{2}D_{3/2}$, labeled by $m_J$, with dotted lines marking their zero-field reference frequencies ($\omega_S$, $\omega_P$, and $\omega_D$). Double-headed arrows indicate the dipole-allowed manifold couplings driven by the $397\text{-nm}$ in-plane cooling laser ($4^{2}S_{1/2}\leftrightarrow 4^{2}P_{1/2}$) and the $866\text{-nm}$ vertical repump and cooling laser ($3^{2}D_{3/2}\leftrightarrow 4^{2}P_{1/2}$). Level scheme redrawn from Fig.~1 of Ref.~\cite{Rohde2010}.} \label{fig:calcium-eight-level} \end{figure}

Turning from the trapping potential to the internal level structure and laser geometry, Fig.~\ref{fig:calcium-eight-level} shows the eight-level internal energy structure modeled for each $^{40}\mathrm{Ca}^{+}$ ion in the $4\,\mathrm{G}$ magnetic field, comprising the two $4^{2}S_{1/2}$ ($m_J=\pm 1/2$), two $4^{2}P_{1/2}$ ($m_J=\pm 1/2$), and four $3^{2}D_{3/2}$ ($m_J=\pm 3/2,\pm 1/2$) Zeeman sublevels split about their zero-field reference frequencies $\omega_S$, $\omega_P$, and $\omega_D$. As illustrated in Fig.~\ref{fig:calcium-eight-level}, the $397\text{-nm}$ cooling laser drives the $4^{2}S_{1/2}\leftrightarrow 4^{2}P_{1/2}$ electric-dipole transitions, while the $866\text{-nm}$ repump laser drives the $3^{2}D_{3/2}\leftrightarrow 4^{2}P_{1/2}$ transitions to return population that decays into the metastable $3^{2}D_{3/2}$ manifold, forming coherent $\Lambda$-type couplings between the $4^{2}S_{1/2}$ and $3^{2}D_{3/2}$ sublevels.

Because optical access from above is restricted to infrared light to suppress photoelectron-induced charging of the electrode surface, the 397-nm cooling beam propagates parallel to the electrode plane along the bisector of the $x$ and $y$ axes, whereas the 866-nm beam propagates along $z$ (Fig.~\ref{fig:trap-geometry}(a)). Consequently, only the 866-nm beam can provide direct Doppler cooling along $z$, and this cooling is expected to be weak~\cite{Ramm2013,Janacek2018}. Both laser beams have a Gaussian transverse intensity profile with a $1/e^2$ radius $w_\ell=70\,\mu\mathrm{m}$, where $\ell$ denotes the 397-nm or 866-nm beam.

\section{Methods for analyzing secular-energy transfer}\label{sec:optimization}

In this section, we formulate a general perturbative framework to quantify how individual heating and cooling mechanisms contribute to changes in secular energy during Doppler cooling in RF Paul traps, illustrating and validating each component on our planar and zigzag three-ion reference system.

\subsection{Short-time perturbative framework}\label{sec:short-time}

During Doppler cooling, RF heating and optical cooling depend on the ions' motion and, in turn, modify it. Over sufficiently short sampling intervals, however, we assume that these mechanisms act as weak perturbations that do not substantially change the ions' secular energy. We therefore use ensembles of laser-free trajectories at a given initial secular energy to approximate the motional statistics over each sampling interval.

Building on this, to characterize the expected motion at a given secular energy, we generate short laser-free trajectories (Sec.~\ref{sec:external}) at a prescribed initial secular energy, using a $200\,\mu\mathrm{s}$ observation window in our reference system. We verify this weak-perturbation assumption numerically in the following subsections: Sec.~\ref{sec:rf-heating} checks the RF-heating side on laser-free trajectories. The optical powers calculated in Sec.~\ref{sec:optical} provide a further check. At $80.0\,\mathrm{K}$, they imply a mean secular-energy loss of $0.18\%$ to $1.04\%$ over $200\,\mu\mathrm{s}$ for the two settings examined.

Given a trap configuration, the same secular energy is compatible with many possible motional states. To characterize the motion statistically at that energy, we generate an ensemble of these short trajectories by randomly sampling the ions' initial motion and RF phase at a prescribed initial secular energy. To capture a full picture of the cooling process to crystallization, we repeat this procedure at representative secular energies spanning from high initial energies to energies near crystallization.

Evaluating individual energy-transfer mechanisms along the same precomputed trajectories allows us to compare their contributions under identical motional conditions. Moreover, because these trajectories are independent of the laser parameters, we can screen all candidate laser settings for a given trap configuration and energy without reintegrating the ions' external motion for each setting.

\subsection{Pair-collision RF heating}\label{sec:rf-heating}

In this subsection, we quantify how RF-induced heating affects the secular energy across trap configurations under the short-time perturbative assumption.

\begin{figure*}[tp]
\centering
\includegraphics[width=.98\linewidth,height=.95\textheight,keepaspectratio]{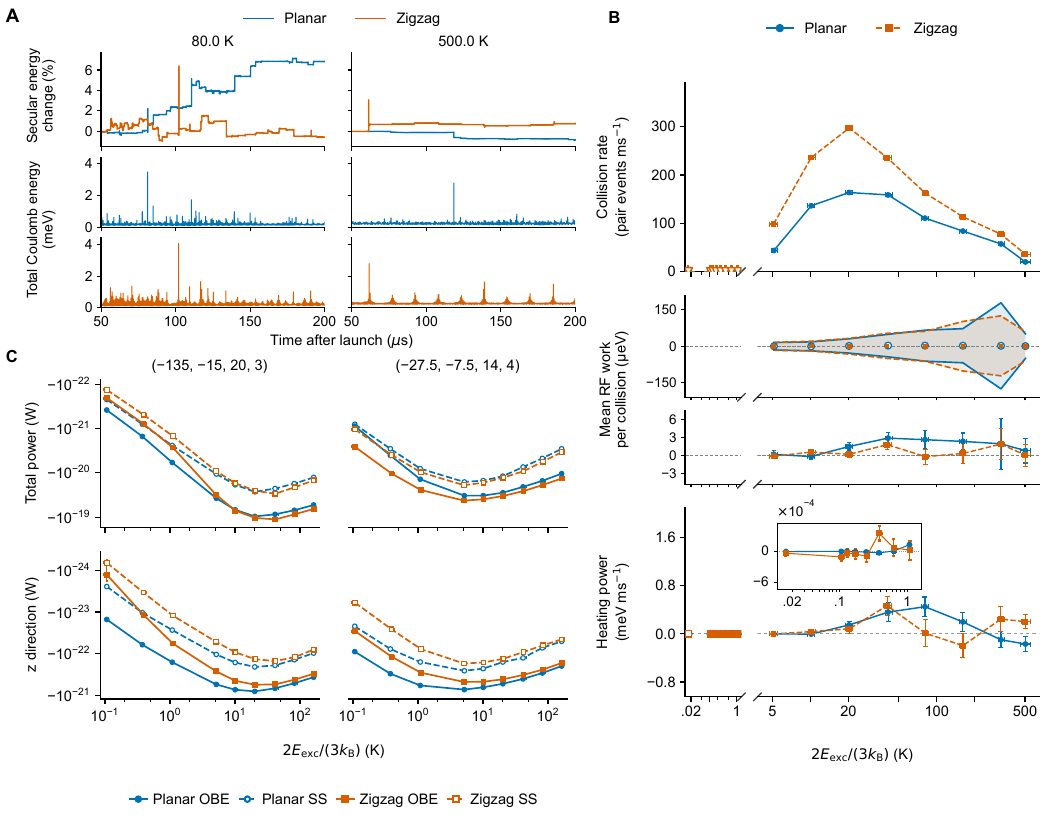}
\caption{RF heating and optical cooling in the planar and zigzag traps. (A) Individual laser-free trajectories from $50$ to $200\,\mu\mathrm{s}$ after launch at nominal secular excess energies of $80.0$ and $500.0\,\mathrm{K}$. Top panels show the percent change in total Floquet secular energy; middle (planar) and bottom (zigzag) panels show the total laboratory-frame Coulomb energy on a common linear scale, where spikes mark close encounters. (B) Ensemble-averaged RF-heating observables from $200$ trajectories per configuration and energy across a broken horizontal axis (secular excess energy in K equivalent). From top to bottom: summed pair collision rate ($\pm 1$ Poisson standard error, SE), pooled mean signed RF work per collision with shaded bands spanning $\pm 1$ standard deviation (SD), magnified mean signed RF work ($\pm 1$ standard error of the mean, SEM), and mean net RF heating power from initial and final secular energies ($\pm 1$ SEM; inset magnifies $\le 1.0\,\mathrm{K}$). Horizontal dashed lines mark zero. A pair event is a contiguous interval with pairwise Coulomb energy above $0.5\,\mathrm{meV}$; no collisions are detected at $\le 1.0\,\mathrm{K}$, leaving the work panels empty below the axis break. (C) Optical powers for all secular motion (top row) and total $z$ motion (bottom row) on inverted negative logarithmic axes (lower curves denote stronger cooling) from steady-state (SS, open symbols, dashed lines) and time-dependent optical Bloch equation (OBE, filled symbols, solid lines) calculations along $40$ trajectories per geometry and energy. Error bars show $\pm 1$ SEM, and column headings give $(\Delta_{397},\Delta_{866},\Omega_{397},\Omega_{866})/(2\pi)$ in MHz.}
\label{fig:rf-secular-energy-traces}
\label{fig:RF_heating}
\label{fig: P_ss_plot}
\end{figure*}

RF heating arises from energy transfer from the trapping field to the secular motion during a close ion encounter, when ion--ion Coulomb interactions disturb the RF motion. Van Mourik \textit{et al.}~\cite{vanMourik2022} illustrated this discrete collision mechanism in laser-free simulations of two ions by giving one ion an initial kinetic energy just above the melting threshold, corresponding to approximately $11\,\mathrm{K}$ on our secular excess-energy scale, $2E_{\mathrm{exc}}/(3k_{\mathrm{B}})$. To test whether this mechanism generalizes to higher energies, more ions, and different trap configurations, Fig.~\ref{fig:rf-secular-energy-traces}A shows single-realization laser-free trajectories for our three-ion reference system from $50$ to $200\,\mu\mathrm{s}$ after launch at initial secular energies of $80.0\,\mathrm{K}$ (left column) and $500.0\,\mathrm{K}$ (right column). In each column, the top panel compares the percent change in Floquet secular energy for both the planar and zigzag configurations, while the middle and bottom panels show the corresponding laboratory-frame Coulomb energies for the planar and zigzag trajectories, respectively. Comparing the secular-energy and Coulomb-energy panels at both initial energies shows that, in both configurations, the secular energy remains nearly constant between encounters and undergoes discrete, step-like changes only when sharp spikes appear in the Coulomb energy, which mark close ion--ion encounters. This correspondence confirms that RF heating in our three-ion system operates through the same discrete collision mechanism across both trap geometries and throughout the higher-energy regime of interest. Moreover, because these discrete jumps keep the secular energy within $7.1\%$ of its initial value over this $200\,\mu\mathrm{s}$ sampling window, the motional state remains weakly perturbed on this timescale, supporting the short-time perturbative treatment in Sec.~\ref{sec:short-time}.

Following van Mourik et al.~\cite{vanMourik2022}, we characterize RF heating by the collision rate and the mean signed RF work per collision. Their reduced model estimates these quantities analytically by assuming independent secular oscillations between collisions. In our treatment, we characterize both quantities statistically using ensembles of short laser-free trajectories that retain the Coulomb interaction throughout the motion. Under the short-time perturbative assumption, the resulting statistics describe RF heating at each representative secular energy for a given trap configuration.

This treatment remains valid when a DC bias has a cross term and makes the force along one axis depend on the ion's displacement along another, as this coupling is included in the trajectory calculation~\cite{Landa2012Mathieu}.

To extract these two parameters, we define a collision event for an ion pair $(i,j)$ as a complete contiguous interval during which its laboratory-frame Coulomb interaction energy exceeds a trap-appropriate threshold $U_c$, chosen following Fig.~3(d) of Ref.~\cite{vanMourik2022} from the onset of appreciable secular-energy spread. For $N>2$ ions, we count collision events separately for each ion pair $(i<j)$ and allow simultaneous encounters involving multiple pairs. In our reference system, comparing the standard deviation of secular-energy changes across peak pairwise Coulomb energies showed that the spread was generally large above $0.5\,\mathrm{meV}$ and became much smaller below it for both trap configurations, supporting the use of $U_c=0.5\,\mathrm{meV}$ as a common threshold.

For a collision event $a$ involving ions $i$ and $j$ over the contiguous interval $[t_a^-, t_a^+]$ during which their Coulomb interaction energy in the laboratory frame exceeds $U_c$, we evaluate the RF work per collision using the equation derived by van Mourik \textit{et al.}~\cite{vanMourik2022}:

\begin{equation}
W_a=
-\int_{t_a^-}^{t_a^+}
\mathbf F_{ij}^{\mathrm C}(t)\cdot
\left[
\mathbf v_{i,\mathrm{micro}}(t)
-\mathbf v_{j,\mathrm{micro}}(t)
\right]\,dt,
\label{eq:rf_event_work}
\end{equation}
where $\mathbf F_{ij}^{\mathrm C}$ is the force on ion $i$ due to ion $j$, evaluated at instantaneous laboratory positions, and $\mathbf v_{i,\mathrm{micro}}=\mathbf v_{i,\mathrm{lab}}-\mathbf v_{i,\mathrm{sec}}$. For each trap configuration and nominal initial secular energy, we collect signed work values $W_a$ from all collisions across the trajectory ensemble. We characterize the energy change per collision by computing the mean and sample standard deviation for each ion pair and for the pooled events from all ion pairs.

We then extract the collision rate $\Gamma_{ij}(E)$ and the overlap fraction $o_{ij}(E)$ for each pair ($i<j$) across the $N_{\mathrm{traj}}$ trajectories in the ensemble. Given trajectory $h$ of duration $T_{\mathrm{obs}}^{(h)}(E)$, let $N_{ij}^{(h)}(E)$ be the number of complete collisions of pair $(i,j)$ and $N_{ij,\mathrm{overlap}}^{(h)}(E)$ be the number of those collisions overlapping an encounter of any other pair:
\begin{equation}
\begin{aligned}
\Gamma_{ij}(E) &= \frac{\sum_{h=1}^{N_{\mathrm{traj}}} N_{ij}^{(h)}(E)}{\sum_{h=1}^{N_{\mathrm{traj}}} T_{\mathrm{obs}}^{(h)}(E)}, \\
o_{ij}(E) &= \frac{\sum_{h=1}^{N_{\mathrm{traj}}} N_{ij,\mathrm{overlap}}^{(h)}(E)}{\sum_{h=1}^{N_{\mathrm{traj}}} N_{ij}^{(h)}(E)}, \qquad i<j.
\end{aligned}
\label{eq:coll_rate}
\end{equation}
Here, $o_{ij}(E)$ estimates the probability that another ion pair collides during a collision of pair $(i,j)$; it is used only in the collision-driven cooling model of Sec.~\ref{sec:collision-model} to capture simultaneous multi-pair collisions, and not in the configuration comparison of Sec.~\ref{sec:rf-comparison}.

We extract the collision rate, mean signed RF work per collision and overlap fractions from the laser-free trajectory ensembles for each target trap configuration and tabulate these quantities at each sampled secular energy. These quantities provide a basis for comparing RF heating across configurations (Sec.~\ref{sec:rf-comparison}) and serve as inputs for the collision-driven model described below (Sec.~\ref{sec:collision-model}).

For our planar and zigzag reference configurations, Fig.~\ref{fig:RF_heating}B shows the resulting RF heating parameters and mean net RF heating power across $200$ sampled trajectories. At each energy and for each trap configuration, the top panel of Fig.~\ref{fig:RF_heating}B shows the sum of the three pair rates, $\Gamma_{\mathrm{coll}}=\Gamma_{12}+\Gamma_{13}+\Gamma_{23}$. In both trap configurations, the summed collision rate $\Gamma_{\mathrm{coll}}$ varied nonmonotonically with secular energy, reaching its highest sampled value at around $20.0\,\mathrm{K}$ and decreasing toward both higher and lower energies. The two middle panels of Fig.~\ref{fig:RF_heating}B show the same mean signed RF work per collision. The upper of the two panels displays the standard deviation to illustrate the spread of energy changes among individual collisions. The lower panel magnifies the mean and displays its standard error to resolve the dependence of the average RF work on secular energy. Although individual collisions span a wide range of positive and negative work, the mean signed RF work varied modestly with secular energy in both trap configurations, with a broad rise at intermediate energies in the planar trap. For each laser-free trajectory, we average the secular energy separately over the first and last $100\,\mathrm{ns}$ of the recorded interval. We calculate the net RF heating power by dividing the difference between the final and initial averages by the time between the window centers ($149.9\,\mu\mathrm{s}$). The bottom panel of Fig.~\ref{fig:RF_heating}B shows the ensemble average of this power, which was small at low secular energies, peaked at intermediate energies, and fluctuated around zero at higher energies. At sampled energies of $1.0\,\mathrm{K}$ and below, we detected no pair collisions, and the ensemble-averaged heating power shown in the bottom inset of Fig.~\ref{fig:RF_heating}B was small, indicating that RF heating contributed little to the mean energy evolution in this low-energy regime.

\subsection{Optical cooling power}\label{sec:optical}

In this subsection, we characterize optical cooling across laser settings and representative secular energies for a given trap configuration. The effect of laser power on ion motion depends on Doppler shifts arising from the ions’ instantaneous velocities along the laser beams. Thus, even at the same secular energy, different ion trajectories can lead to different optical forces due to micromotion~\cite{Wesenberg2007}.

\subsubsection{Steady-state estimate of directional optical cooling}\label{sec:steady-state-power}

We aim to quantify the steady-state directional optical cooling powers along each principal axis across laser settings and sampled secular energies for a given trap configuration. Under the short-time perturbation assumption (Sec.~\ref{sec:short-time}), the optical forces are treated as changing the ions' secular energy only weakly over a short sampling interval, allowing us to decouple the laser-dependent optical response from the external dynamics and evaluate it along the precomputed laser-free trajectories. We further assume that the internal state follows the steady state set by the instantaneous local values of the effective laser parameters, which is valid when the effective detunings and local laser intensities change little during the internal relaxation time~\cite{Wesenberg2007,Janacek2018}. This assumption allows us to evaluate the optical force at each time step directly from the instantaneous local laser parameters, avoiding computationally expensive time-dependent propagation of the internal state. Building on this, for each laser setting, we interpolate the same precomputed force table along the laser-free trajectories given by Sec.~\ref{sec:external}. This allows us to compare directional optical powers across many laser settings at each sampled secular energy without reintegrating the ion motion or the optical Bloch equations.

In general, we evaluate the optical force along each trajectory by precomputing a steady-state force table on a grid indexed by the local effective detunings and Rabi frequencies of the cooling lasers, solving the stationary optical Bloch equations for the ion's internal level structure and refining the grid near any sharp coherent dark resonances. For our two-laser $^{40}\mathrm{Ca}^{+}$ reference system, this forms a four-dimensional grid on which we solve the eight-level optical Bloch equations for the stationary density matrix and store the optical force associated with the phase and amplitude gradients of both beams. The base grid spans $\Delta_{397}^{\mathrm{eff}}/(2\pi)\in[-795,350]\,\mathrm{MHz}$ and $\Delta_{866}^{\mathrm{eff}}/(2\pi)\in[-350,350]\,\mathrm{MHz}$, with both local effective Rabi frequencies $\Omega_\ell^{\mathrm{eff}}/(2\pi)$ ranging from 0 to 80~MHz. The detuning ranges were chosen to capture the optical forces that contribute appreciably to the calculated power. For example, at the 397-nm detuning boundary, the largest magnitude of the optical force for that beam is $0.47\%$ of its maximum over the full table. Both detuning axes have a base spacing of $2.5\,\mathrm{MHz}$, which we refine near two-photon Raman resonances where EIT sharply suppresses photon scattering. Each Raman resonance center is the two-photon detuning at which the two lasers resonantly couple a pair of $4S_{1/2}$ and $3D_{3/2}$ Zeeman sublevels. Near these centers, EIT suppresses photon scattering over a narrow detuning range, producing a sharp variation in optical force. Because a coarse force table can smooth over this feature during interpolation and overestimate the cooling at those velocities, we include each resonance center explicitly and use a two-photon detuning spacing of $0.25\,\mathrm{MHz}$ within $2\,\mathrm{MHz}$ of each center.

With this force table constructed, we evaluate the optical force for a fixed laser setting at each time step along stored trajectory $h$ of ion $i$ using Eq.~\eqref{eq:effective_laser_parameters}: the ion's laboratory velocity sets the effective detuning of each beam, and its transverse distance from each beam axis sets the corresponding effective Rabi frequency. Interpolating the tabulated force coefficients at the local effective laser parameters yields the instantaneous steady-state optical force on ion $i$.

To determine how the optical force changes the ions' secular energy at each laser setting, we first calculate the time-averaged optical cooling power for each trajectory and then average these values over the ensemble at fixed trap configuration and initial secular energy $E$. To isolate the power transferred to the secular motion, we pair the instantaneous optical force with the Floquet secular velocity~\cite{Wesenberg2007} rather than the full laboratory-frame velocity, which would also include optical work done on the ions' micromotion. We project the steady-state optical force and the secular velocity onto each principal motional axis $\alpha$ (corresponding to laboratory axes $x$, $y$, and $z$ in our reference configurations). For a candidate laser setting $\boldsymbol{\lambda}$ [equal to $(\Delta_{397},\Delta_{866},\Omega_{397},\Omega_{866})$ in our reference system],
\begin{equation}
\begin{aligned}
\overline{P}_\alpha^{\mathrm{ss}}(E;\boldsymbol{\lambda})
&=
\frac{1}{N_E}\sum_{h=1}^{N_E}
\frac{1}{T_h}\int_{t_h}^{t_h+T_h}\\
&\quad{}\times \sum_{i=1}^{N}
F_{i,\alpha}^{\mathrm{ss},h}(t;\boldsymbol{\lambda})\,
v_{i,\alpha}^{\mathrm{sec},h}(t)\,\mathrm{d}t .
\end{aligned}
\label{eq:directional_steady_state_power}
\end{equation}
For trajectory $h$, $t_h$ is the start of the analysis window and $T_h$ is its duration. Integrating the directional power summed over all $N$ ions gives the optical work along $\alpha$ during this window. We divide this work by $T_h$ to obtain the mean power for that trajectory, then average the trajectory means with equal weight over the $N_E$  trajectories at initial secular energy $E$. We sum the directional powers over all principal axes $\alpha$ to obtain the total optical power and report standard errors across trajectories
for both the directional and total powers.

When optical access is restricted, weak optical damping along a constrained axis can leave the corresponding center-of-mass (COM) mode with high energy after the other modes have cooled. In our reference system, total $z$ motion includes both center-of-mass and relative motion along $z$. We evaluate the COM-$z$ mode separately. A common displacement of all three ions leaves their Coulomb energy unchanged, so Coulomb forces cannot directly transfer energy from this mode to the relative motion. When the initial COM-$z$ energy is large, much of its decay can occur against a cold motional background. To characterize this regime, we generate a new set of trajectory ensembles with only the COM-$z$ mode excited to a prescribed secular energy, with all other modes at equilibrium. Based on these trajectories, we calculate the optical cooling power of the COM-$z$ mode from the net optical force along $z$ and the secular velocity of the center of mass,

\begin{equation}
\begin{gathered}
P_{\mathrm{COM},z}^{\mathrm{ss}}(E;\boldsymbol{\lambda})
=
\frac{1}{N_E}\sum_{h=1}^{N_E}
\frac{1}{T_h}\int_{t_h}^{t_h+T_h}\\
{}\times \left(\sum_{i=1}^{3} F_{i,z}^{\mathrm{ss},h}(t;\boldsymbol{\lambda})\right)
\left(\frac{1}{3}\sum_{j=1}^{3} v_{j,z}^{\mathrm{sec},h}(t)\right)
\,\mathrm{d}t .
\end{gathered}
\label{eq:com_z_optical_power}
\end{equation}

For the planar and zigzag trap configurations, we tabulate the steady-state optical powers for the $x$ and $y$ directions, total $z$ motion, and the COM-$z$ mode, as well as the total optical power as functions of the laser setting and initial secular energy. Figure~\ref{fig:RF_heating}C illustrates the resulting energy dependence of the steady-state powers as dashed lines for two representative laser settings, $(\Delta_{397},\Delta_{866},\Omega_{397},\Omega_{866})/(2\pi)=(-135,-15,20,3)\,\mathrm{MHz}$ in the left column and $(-27.5,-7.5,14,4)\,\mathrm{MHz}$ in the right column, plotting the total optical power in the top row and the optical power for total $z$ motion in the bottom row.  Across all four panels, both settings exhibit nonmonotonic cooling power, reaching their strongest cooling at intermediate secular energies and weakening toward both ends of the sampled range. For a given laser setting, maximum cooling occurs at the same secular energy in both configurations, indicating that the laser parameters primarily determine the secular energy at which cooling is strongest in these examples. The more strongly red-detuned setting in the left column of Fig.~\ref{fig:RF_heating}C peaks near $20.0\text{--}40.0\,\mathrm{K}$, whereas the less detuned setting in the right column of Fig.~\ref{fig:RF_heating}C peaks near $5.0\,\mathrm{K}$. This result indicates that the cooling power of a fixed laser setting varies substantially over the cooling trajectory; consequently, a comparison at a single energy would favor different settings depending on the energy chosen. Comparing the top and bottom rows of Fig.~\ref{fig:RF_heating}C also shows that cooling of total $z$ motion is roughly two orders of magnitude weaker than total cooling and is systematically reduced in the zigzag configuration relative to the planar configuration. Finally, Fig.~\ref{fig:RF_heating}C overlays the corresponding time-dependent optical Bloch equation powers as solid lines on the same trajectory ensembles. Both methods yield identical signs and similar energy trends, but the steady-state approximation systematically underestimates the cooling magnitude, an effect we quantify and correct in the next subsection.

\subsubsection{Correction to the steady-state approximation}\label{sec:power-correction}
To account for the finite response time of the ions' internal states, we solve the time-dependent optical Bloch equations (OBEs) without invoking the steady-state assumption. Using these solutions, we construct and validate a correction to the steady-state total optical power across the energies where RF heating is appreciable.

The steady-state approximation assumes that the internal state responds to changes in the laser interaction Hamiltonian and relaxes to its steady state before the Doppler shifts or local laser intensities change appreciably. Because RF micromotion modulates the Doppler shifts at the trap drive frequency ($24.74\,\mathrm{MHz}$ in our reference system), the effective detunings can change appreciably before the internal state relaxes, making the optical force depend on both the instantaneous local laser parameters and the ion's recent internal-state evolution~\cite{Janacek2018,Kato2023}.

Figure~\ref{fig: P_ss_plot}C compares the optical powers obtained from the steady-state approximation and the time-dependent optical Bloch equations (OBEs) along the same trajectories. As illustrated in Fig.~\ref{fig: P_ss_plot}C and confirmed across a wide range of laser settings, the steady-state approximation generally captures the sign and qualitative energy dependence of the optical power, but its magnitude can be substantially underestimated. This magnitude error is critical in the intermediate-energy regime where optical cooling competes closely with RF heating: for example, in preliminary full simulations of our reference system spanning a wide range of laser settings, we observed plateaus in the secular energy during cooling from $100.0$ to $5.0\,\mathrm{K}$, indicating that RF heating power can be comparable in magnitude to the optical cooling power and potentially impede cooling in this energy region. Determining whether the ions lose energy overall therefore requires a sufficiently accurate estimate of the optical cooling power to compare its magnitude with the RF heating power.

Since the two calculations generally agree on the sign of the total optical power, we examine whether their ratio can be used to correct its magnitude. For a given laser setting, we propagate the internal density matrix $\rho_i^h(t)$ of each ion $i$ along a prescribed laser-free trajectory $h$ using the time-dependent OBEs. At time $t$, we evaluate the optical force using the density-matrix form of Eq.~\eqref{eq:optical-force} and calculate the instantaneous total optical power from its work on the secular motion,
\begin{equation}
\begin{aligned}
\mathbf{F}_{i}^{\mathrm{OBE},h}(t)
&= -\operatorname{Tr}\!\left[\rho_i^{h}(t)\,\nabla_{\mathbf{r}_i} H_{\mathrm{int},i}\right],\\
P^{\mathrm{OBE},h}(t)
&= \sum_{i=1}^{N}\mathbf{F}_{i}^{\mathrm{OBE},h}(t)\cdot\mathbf{v}_{i}^{\mathrm{sec},h}(t).
\end{aligned}
\label{eq:obe-secular-power}
\end{equation}
The gradient $\nabla_{\mathbf{r}_i} H_{\mathrm{int},i}$ is evaluated at the ion's laboratory position and includes the phase and amplitude gradients of the cooling laser beams. For the same laser setting and trajectory $h$, we obtain the steady-state force $\mathbf{F}_{i}^{\mathrm{ss},h}(t)$ by replacing $\rho_i^h(t)$ in the force expression with the stationary density matrix for the local laser parameters at time $t$. The corresponding instantaneous total optical power is $P^{\mathrm{ss},h}(t)=\sum_{i=1}^{N}\mathbf{F}_{i}^{\mathrm{ss},h}(t)\cdot\mathbf{v}_{i}^{\mathrm{sec},h}(t)$.

For each laser setting and trap configuration, we evaluate the total optical powers transferred to the secular motion using both the time-dependent OBEs and the steady-state approximation. Averaging each power over the same measurement window on each trajectory and then across the trajectory ensemble at the same initial secular energy yields the ensemble-averaged net optical powers $\overline{P}_{\mathrm{OBE}}$ and $\overline{P}_{\mathrm{ss}}$, respectively. We define the correction factor as the ratio of the ensemble means of the net optical power, $C_P=\overline{P}_{\mathrm{OBE}}/\overline{P}_{\mathrm{ss}}$. In our reference system, the trajectories were sampled every $0.5\,\mathrm{ns}$, and the internal dynamics were integrated using a fourth-order Runge--Kutta method with a maximum step of $0.125\,\mathrm{ns}$. We allowed $2\,\mu\mathrm{s}$ of internal-state evolution before averaging to reduce sensitivity to the initial state. Power averaging began at trajectory time $125.2\,\mu\mathrm{s}$ and continued for $150\,\mu\mathrm{s}$ in the planar trap and $300\,\mu\mathrm{s}$ in the zigzag trap. We selected the integration step, waiting time, and averaging windows from convergence tests of the mean power at representative settings.

\begin{figure*}[tp]
\centering
\includegraphics[width=.98\linewidth,height=.95\textheight,keepaspectratio]{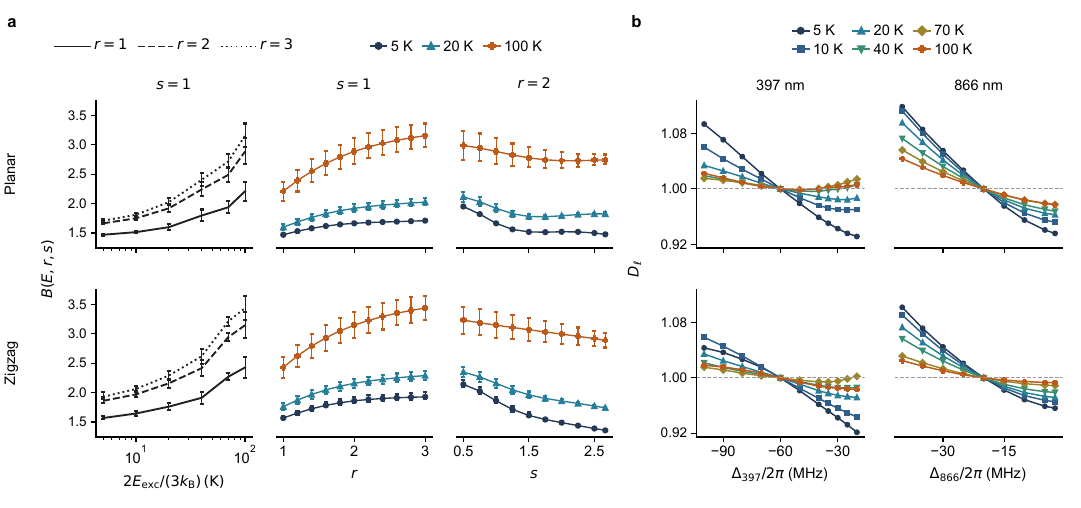}
\caption{Parameter dependence of the correction factor for the steady-state total optical power. Planar and zigzag results appear in the top and bottom rows, respectively. (a) Baseline factor $B(E,r,s)$, the ratio of mean time-dependent optical Bloch equation (OBE) power to mean steady-state power at $(\Delta_{397},\Delta_{866})/(2\pi)=(-60,-20)\,\mathrm{MHz}$, where $E$ is the excess secular energy label, $r=\Omega_{397}/\Omega_{866}$, and $s=\Omega_{866}/(2\pi\times 15\,\mathrm{MHz})$. The three columns vary $E$ at $s=1$ (left), $r$ at $s=1$ (middle), and $s$ at $r=2$ (right); bars show $95\%$ confidence intervals for the paired power ratios from $10$ trajectories per condition. (b) Multiplicative detuning factors $D_{397}$ (left) and $D_{866}$ (right) at six energies, each obtained as the geometric mean of $C_P/B$ over sampled $(r,s)$ with the other detuning fixed at its reference value. Horizontal dashed lines mark unity (no detuning correction). The product $BD_{397}D_{866}$ multiplies the steady-state power.}
\label{fig:correction}
\label{fig:cp-detuning}
\end{figure*}

Because evaluating $C_P$ directly across a high-dimensional space of energies and laser parameters is computationally prohibitive, the practical approach is to construct a compact surrogate tailored to the ion's drive parameters and validate it against held-out time-dependent OBE evaluations. For our two-laser $^{40}\mathrm{Ca}^{+}$ reference system, we evaluated $C_P$ across a range of laser detunings and Rabi frequencies at initial secular excess energies $E$ spanning $5.0\text{--}100.0\,\mathrm{K}$ for both the planar and zigzag configurations. In both configurations, the dependence of $C_P$ on the two Rabi frequencies varied with the initial secular energy $E$ (Fig.~\ref{fig:correction}(a)). We characterized this dependence at the reference detunings $(\Delta_{397},\Delta_{866})/(2\pi)=(-60,-20)\,\mathrm{MHz}$ by varying the Rabi-frequency ratio $r=\Omega_{397}/\Omega_{866}$ and the common scale $s=\Omega_{866}/(2\pi\times15\,\mathrm{MHz})$. The resulting values of $C_P$ define a baseline $B(E,r,s)$ for each configuration. To determine the effect of detuning, we then varied one laser detuning at a time while holding the other at its reference value. At fixed energy, the normalized correction $C_P/B$ showed a similar dependence on detuning across the sampled Rabi settings. Across both trap configurations, the deviation from the geometric mean at each energy and detuning was at most $5.4\%$ at the sampled energies of $20\,\mathrm{K}$ and above and reached $16.4\%$ at $5\,\mathrm{K}$ (Supplemental Fig.~S1). We therefore describe each laser's contribution by an energy-dependent factor separate from $B(E,r,s)$, $D_{397}$ or $D_{866}$, equal to unity at its reference detuning (Fig.~\ref{fig:correction}(b)). For settings in which both detunings vary, we approximate the correction by the product

\begin{equation}
\begin{aligned}
\tilde{C}_P &= B(E,r,s)\,D_{397}(E,\Delta_{397})\,D_{866}(E,\Delta_{866}), \\
\overline{P}_{\mathrm{pred}} &= \overline{P}_{\mathrm{ss}}\tilde{C}_P.
\end{aligned}
\label{eq:cp_factorized}
\end{equation}

Figure~\ref{fig:correction}(a) shows that the steady-state approximation underestimates the cooling magnitude by a larger factor at higher secular energy. In the left column of Fig.~\ref{fig:correction}(a), for example, $B$ at $r=2$ and $s=1$ rises from $1.66$ to $2.89$ in the planar trap and from $1.86$ to $3.14$ in the zigzag trap between $5.0$ and $100.0\,\mathrm{K}$. A possible physical interpretation of this trend is that, at higher energies, the ions sample a wider range of Doppler shifts and can sweep through resonance before the internal populations reach their instantaneous steady-state values~\cite{Janacek2018}. In addition, the middle and right columns of Fig.~\ref{fig:correction}(a) show how $B$ varies with the excitation and repumping drives. At fixed $s=1$ in the middle column of Fig.~\ref{fig:correction}(a), $B$ increases with $r$. This behavior may reflect stronger 397-nm excitation transferring more population into $D_{3/2}$ through spontaneous decay while the 866-nm repump drive remains fixed. The relatively weaker repump could then leave some of this excess population in $D_{3/2}$ until the next resonance passage, causing the cooling power to deviate further from its instantaneous steady-state value. By contrast, at fixed $r=2$ in the right column of Fig.~\ref{fig:correction}(a), the correction $B$ is smaller at the upper end of the scan, which is consistent with stronger drives at larger $s$ allowing the internal populations to relax more rapidly toward their instantaneous steady-state values.

In contrast to the dependence on energy and Rabi frequencies in Fig.~\ref{fig:correction}(a), the multiplicative detuning factors $D_{397}$ (left column) and $D_{866}$ (right column) in Fig.~\ref{fig:correction}(b) have a much smaller effect in both the planar (top row) and zigzag (bottom row) configurations, remaining within approximately $\pm 10\%$ of unity across the sampled detuning ranges. This weaker sensitivity likely arises because the Rabi frequencies directly govern the optical-pumping and internal-state relaxation rates. By contrast, the laser detunings affect the discrepancy between the time-dependent OBE and steady-state powers only indirectly, by shifting the resonant velocities and altering how the internal state evolves during resonance passages.

We constructed separate correction tables for the planar and zigzag configurations. For each configuration, we tabulated the simulated cooling-power ratio $C_P$ at the reference detunings as $B(E,r,s)$. To obtain each entry of $D_\ell(E,\Delta_\ell)$, we took the geometric mean of $C_P/B$ over the sampled Rabi settings at that energy and detuning. For a given laser setting and initial secular energy, we interpolate $\ln B$ trilinearly in $(E,r,s)$ and each $\ln D_\ell$ bilinearly in $(E,\Delta_\ell)$. Exponentiating the sum of the three logarithms gives $\tilde{C}_P$ in Eq.~\eqref{eq:cp_factorized}, which we multiply by the tabulated steady-state total power to obtain $\overline{P}_{\mathrm{pred}}$.

To validate the complete factorized correction and interpolation procedure, we held the constructed tables fixed and evaluated 130 held-out combinations of energy and laser parameters per trap configuration. In every test, both the cooling detuning $\Delta_{397}$ and the repump detuning $\Delta_{866}$ differed from their reference values, probing whether the two factors obtained from separate detuning scans remain accurate when both detunings vary simultaneously, and 100 of the 130 combinations lay between adjacent tabulated energies to test interpolation in energy. For each combination, we compared the predicted total power with the mean time-dependent OBE power from ten independent test trajectories. The correction reduced the median absolute relative error from $49.4\%$ to $2.17\%$ in the planar trap and from $52.5\%$ to $2.69\%$ in the zigzag trap (Supplemental Fig.~S2). The corresponding 95th-percentile errors after correction were $7.46\%$ and $10.28\%$. The corrected power had the same sign as the OBE power in every test.

Applying a similar model, we separately constructed and validated the correction table for the optical power of the COM-$z$ mode against a cold background. The median absolute relative error was $5.98\%$ for the planar configuration and $8.27\%$ for the zigzag configuration. The corresponding 95th percentiles were $21.58\%$ and $33.55\%$. In both cases, evaluating the optical force with the steady-state approximation predicted the correct sign of the cooling power in every test.

For another ion species or laser-cooling scheme, the specific surrogate form, or direct low-dimensional interpolation for a single-laser transition, would need to be chosen and validated analogously using held-out OBE evaluations.

\subsection{Spontaneous-emission recoil heating}\label{sec:recoil}

We analyze the secular energy change caused by spontaneous emission using the same time-dependent OBE solutions used to evaluate the optical force in Sec.~\ref{sec:power-correction}. Ions in different trap potentials sample different Doppler shifts and laser intensities along their trajectories, which can alter their spontaneous-emission rates~\cite{Kato2023}.

For a spontaneous-emission event, the change in secular energy $\Delta E_{\mathrm{sec}}$ caused by the recoil kick $\mathbf{p}_i \to \mathbf{p}_i - \hbar k_\mu \hat{\mathbf{n}}$ depends on the emitting ion's velocity and position in the trap. At typical laboratory magnetic fields, Zeeman shifts are negligible compared with optical transition frequencies (changing the recoil momentum by less than $1.5\times 10^{-8}$ of its zero-field value at $4\,\mathrm{G}$ in our $^{40}\mathrm{Ca}^{+}$ reference system). We therefore neglect the small Zeeman shifts in photon frequency when calculating recoil and use a single photon wavenumber $k_\mu$ within each decay branch. As in the full simulation (Secs.~\ref{sec:internal} and~\ref{sec:full-simulation}), we assume an isotropic distribution of emission directions for each decay channel. Following Maitra \textit{et al.}~\cite{Maitra2019}, we expand $E_{\mathrm{sec}}$ to second order in the recoil-induced momentum change about the motional state immediately before emission; under isotropic emission, the linear term averages to zero, leaving the mean energy change per spontaneous emission as
\begin{equation}
\left\langle \Delta E_{\mathrm{sec}} \right\rangle_{\hat{\mathbf n}}
\simeq
\frac{(\hbar k_\mu)^2}{6}
\nabla_{\mathbf p_i}^{2} E_{\mathrm{sec}} .
\label{eq:mean-recoil-increment}
\end{equation}
Here $k_\mu$ is the photon wavenumber for decay channel $\mu$, and the brackets denote an average over the emission direction $\hat{\mathbf n}$. The Laplacian is taken with respect to the emitting ion's laboratory momentum $\mathbf p_i$ at the moment of emission with fixed position and RF phase.

For each selected laser setting, we use the time-dependent optical
Bloch solution $\rho_i^h(t)$ from each trajectory to weight the mean recoil increment in Eq.~\eqref{eq:mean-recoil-increment} by the instantaneous rate of each spontaneous-emission channel. The mean recoil heating power is
\begin{equation}
\overline P_{\mathrm{rec}}
=
\left\langle
\sum_{i=1}^{N}\sum_\mu
\operatorname{Tr}\!\left[J_\mu^\dagger J_\mu\,\rho_i^h(t)\right]
\left\langle\Delta E_{\mathrm{sec}}\right\rangle_{\hat{\mathbf n}}
\right\rangle_{\!\mathrm{time,\,trajectories}} .
\label{eq:recoil-heating-power}
\end{equation}
Here, $\mu$ runs over all allowed spontaneous-decay channels (the Zeeman-resolved $4P_{1/2}\to 4S_{1/2}$ and $4P_{1/2}\to 3D_{3/2}$ decays in $^{40}\mathrm{Ca}^{+}$). The trace gives the instantaneous photon scattering rate for each decay channel~\cite{Dalibard1992}. Then, the rate and recoil increment in each summand are evaluated for the same ion, decay channel and trajectory sample. We first average over the sampled times of each trajectory and then over trajectories.

In our reference system, to estimate the largest relative effect of spontaneous-emission recoil on cooling, we quantified the fraction of the optical cooling power offset by recoil heating in the mode most weakly cooled, the COM-$z$ mode (with secular energy $E_{\mathrm{COM},z}$). With only this mode excited, mean recoil heating amounted to $0.075$--$0.49\%$ of the magnitude of the mean optical cooling power at $2E_{\mathrm{COM},z}/(3k_{\mathrm{B}})=5.0, 20.0,$ and $40.0\,\mathrm{K}$ across five laser settings in both trap configurations. The sampled detunings $\Delta_{397}/(2\pi)$ ranged from $-100$ to $-50\,\mathrm{MHz}$, with $(\Delta_{866},\Omega_{397},\Omega_{866})/(2\pi)=(-27.5,70,27)\,\mathrm{MHz}$. At $1.0\,\mathrm{K}$, the fraction rose to $0.40$--$1.22\%$ for the planar settings and $2.02$--$4.56\%$ for the zigzag settings. The recoil heating power and the optical cooling power depend differently on secular energy. From $5.0$ to $1.0\,\mathrm{K}$, the magnitude of the optical cooling power fell by a factor of $1.45$--$15.64$, while recoil heating changed by at most $6.2\%$ at each setting, so recoil becomes more significant at low energy.

These results support neglecting recoil heating in the intermediate-energy regime where optical cooling competes with RF heating. At sufficiently low secular energies, however, photon scattering persists even as the optical cooling power decreases, and recoil heating can offset or even reverse weak cooling. Because evaluating recoil with this trajectory-based method requires solving the time-dependent OBEs for every laser setting and representative energy, it is impractical to apply across the broad search over laser settings. We therefore omit recoil from the screening stages of Sec.~\ref{sec:laser-screening}, relying on full semiclassical simulations of the shortlisted candidates to capture recoil effects. Developing a more efficient way to incorporate low-energy recoil into broad screening remains a direction for future work (Sec.~\ref{sec:limitations}).

\subsection{Collision-driven simplified simulation of cooling dynamics in the presence of RF heating}\label{sec:collision-model}

With the trap geometry and configuration fixed, we analyze the competition between optical cooling and RF heating during the intermediate-energy interval where RF heating is appreciable. The time taken to cool between two representative energies can be much longer than the interval over which the perturbative assumption is valid. As Doppler cooling changes the secular energy and motional state, the collision statistics and the resulting RF heating also change. Comparing only ensemble-averaged optical and RF powers at fixed energies misses both this continuous energy evolution and trajectory-to-trajectory stochastic fluctuations,  where a sequence of positive-work collisions can stall or reverse cooling even when the mean net power is negative.

We therefore propagate a reduced stochastic collision-driven model combining tables of corrected optical power with simulated pairwise collision statistics obtained using the method of Sec.~\ref{sec:rf-heating}. Following the collision picture of van Mourik et al.~\cite{vanMourik2022}, we treat RF energy transfer as an instantaneous change in secular energy at each collision and Doppler cooling as a continuous change between collisions.

In general, the reduced model can track either the total secular excess energy $E_{\mathrm{exc}}$ alone (when all motional axes are cooled at comparable rates) or separate out one or more weakly cooled center-of-mass modes that decouple from the relative motion. In our reference system, we separately track the energy $E_{\mathrm{COM},z}$ of the weakly cooled COM-$z$ mode (Sec.~\ref{sec:steady-state-power}) and the remaining secular excess energy $E_{\mathrm{R}} = E_{\mathrm{exc}} - E_{\mathrm{COM},z}$.

For each laser setting, we denote the optical cooling power of the COM-$z$ mode by $P_z$ and obtain it from Eq.~\eqref{eq:com_z_optical_power} using the laser-free trajectory ensembles described in Sec.~\ref{sec:steady-state-power}. For $P_{\mathrm R}$, we generate a separate ensemble of laser-free trajectories (Sec.~\ref{sec:external}) at each prescribed initial secular excess energy $E_0$, with $E_{\mathrm R}(0)=E_0$ distributed among the remaining modes and $E_{\mathrm{COM},z}(0)=0$. We subtract the COM-$z$ power from the total power on each trajectory before averaging to obtain $P_{\mathrm R}$. We apply the OBE correction of Sec.~\ref{sec:power-correction} to both powers.

In the harmonic trap model, center-of-mass motion adds the same displacement and micromotion velocity to all ions, leaving the pair separations and relative micromotion velocities in Eq.~\eqref{eq:rf_event_work} unchanged. We therefore use only the second ensemble to tabulate each ion pair's collision rate, signed RF work statistics, and overlap fraction as functions of $E_{\mathrm R}$ (Sec.~\ref{sec:rf-heating}).

Between successive collisions, $E_{\mathrm R}$ and $E_{\mathrm{COM},z}$ evolve independently under their respective optical cooling powers according to
\begin{equation}
\begin{aligned}
E_{\mathrm R}(t) &= E_{\mathrm R}(t_n^+) + \int_{t_n}^{t} P_{\mathrm R}\!\left(E_{\mathrm R}(u);\boldsymbol{\lambda}\right)\,\mathrm{d}u, \\
E_{\mathrm{COM},z}(t) &= E_{\mathrm{COM},z}(t_n^+) + \int_{t_n}^{t} P_z\!\left(E_{\mathrm{COM},z}(u);\boldsymbol{\lambda}\right)\,\mathrm{d}u,
\\
&\hspace{1em} t < t_{n+1}.
\end{aligned}
\label{eq:intercollision_cooling}
\end{equation}
Here $t_n$ is the time of the most recent collision, $E_{\mathrm{R}}(t_n^+)$ and $E_{\mathrm{COM},z}(t_n^+)$ are the two energy components immediately after that collision, and $\boldsymbol{\lambda}$ specifies the laser setting. We interpolate $P_z$ at the current $E_{\mathrm{COM},z}$ and $P_{\mathrm R}$ at the current $E_{\mathrm R}$.

To determine the next collision time as the optical power changes $E_{\mathrm R}$, we follow the cooling trajectory given by Eq.~\eqref{eq:intercollision_cooling}. At each energy along this trajectory, we linearly interpolate the RF-heating table to obtain the collision rate $\Gamma_p(E_{\mathrm R})$ for each ion pair $p$ [with $p\in\{(1,2),(1,3),(2,3)\}$ for $N=3$]. The sum of these rates gives the instantaneous trigger rate $\Lambda(E_{\mathrm R})$. Because this rate varies as the energy changes, the waiting time depends on the rate accumulated since the preceding collision at $t_n$. The next collision occurs at the earliest time $t_{n+1}$ at which the integrated total collision rate reaches a random threshold $\xi_n$ drawn from a unit-mean exponential distribution,
\begin{equation}
\begin{aligned}
\Lambda(E_{\mathrm R})&=\sum_p\Gamma_p(E_{\mathrm R}),
\\
\int_{t_n}^{t_{n+1}}\Lambda\!\left(E_{\mathrm R}(u)\right)\,\mathrm{d}u&=\xi_n,
\qquad
\xi_n\sim\operatorname{Exp}(1).
\end{aligned}
\label{eq:collision_clock}
\end{equation}

Once the next collision time $t_{n+1}$ is determined, the optical evolution in Eq.~\eqref{eq:intercollision_cooling} gives the energies $E_{\mathrm{R}}(t_{n+1}^-)$ and $E_{\mathrm{COM},z}(t_{n+1}^-)$ immediately before this collision. Knowing $E_{\mathrm R}(t_{n+1}^{-})$,  we select the triggering pair $p_\ast$ in proportion to its collision rate. To include the possibility that collisions of multiple pairs occur simultaneously, we also include each other pair $p$ independently with the overlap probability $o_p(E_{\mathrm R}(t_{n+1}^{-}))$ defined in Eq.~\eqref{eq:coll_rate}. Let $I_p=1$ if the pair $p$ participates in the event and $I_p=0$ otherwise. The pair-selection rule is
\begin{equation}
\begin{aligned}
\Pr(p_\ast=p)&=\frac{\Gamma_p(E_{\mathrm R}(t_{n+1}^{-}))}{\Lambda(E_{\mathrm R}(t_{n+1}^{-}))},
\qquad
I_{p_\ast}=1,
\\
I_p&\sim\operatorname{Bernoulli}\!\left(o_p(E_{\mathrm R}(t_{n+1}^{-}))\right)
\quad (p\ne p_\ast).
\end{aligned}
\label{eq:collision_pair_selection}
\end{equation}

For each participating pair, the mean of its signed RF work $\mu_p$ and standard deviation $\sigma_p$ are obtained by interpolating RF heating statistics at $E_{\mathrm R}(t_{n+1}^{-})$. For each participating pair $p$, we draw the signed RF work $W_p$ from a Gaussian distribution with mean $\mu_p$ and standard deviation $\sigma_p$. The pre-collision energy $E_{\mathrm R}(t_{n+1}^{-})$ already includes the optical work accumulated since the preceding collision. We therefore add the RF work of all participating pairs to $E_{\mathrm R}(t_{n+1}^{-})$ in a single update:
\begin{equation}
\begin{aligned}
W_p &\sim \mathcal N\!\left(\mu_p(E_{\mathrm R}(t_{n+1}^{-})),\sigma_p^2(E_{\mathrm R}(t_{n+1}^{-}))\right),\\
E_{\mathrm R}(t_{n+1}^{+}) &= E_{\mathrm R}(t_{n+1}^{-})+\sum_p I_p W_p,
\\
E_{\mathrm{COM},z}(t_{n+1}^{+}) &=E_{\mathrm{COM},z}(t_{n+1}^{-}).
\end{aligned}
\label{eq:collision_energy_update}
\end{equation}
Here, the superscript $+$ denotes the energy immediately after the collision. The signed RF work can increase or decrease $E_{\mathrm R}$, while the COM-$z$ energy is unchanged by encounters. These post-collision energies provide the initial conditions for optical cooling up to the next event.

\section{Multistage laser setting selection and ranking}\label{sec:laser-screening}

We combine the energy-transfer calculations developed in Sec.~\ref{sec:optimization} into a multistage protocol for identifying laser settings that cool a hot ion cloud into a stable Coulomb crystal.

\begin{figure*}[tp]\centering
\includegraphics[width=\textwidth]{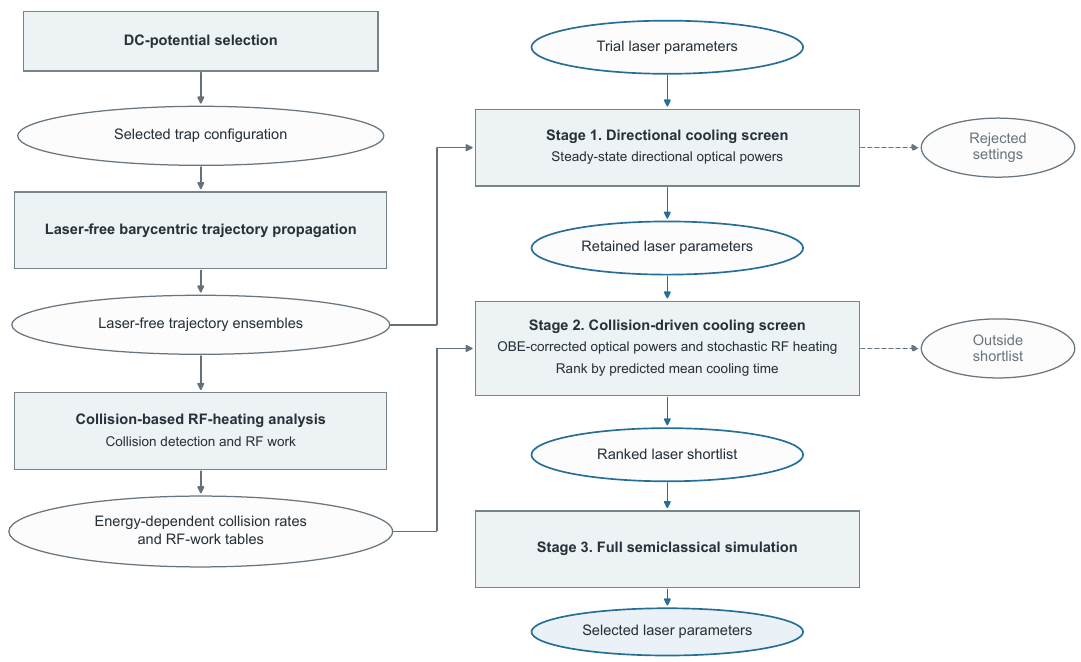}
\caption{Multistage workflow for selecting Doppler-cooling laser parameters. Along the left branch, trap-specific precomputation starts from DC-potential selection (when trap curvatures are tunable) or a fixed DC configuration, generates ensembles of laser-free $N$-ion trajectories once, and extracts energy-dependent tables of collision rates and RF work. Along the right branch, these precomputed inputs are reused to screen trial laser settings ($595{,}350$ in our reference system) through three stages: Stage~1 filters directional cooling signs using steady-state optical powers, Stage~2 tests cooling against stochastic RF heating using optical Bloch equation (OBE) power corrections and ranks surviving settings by predicted mean cooling time, and Stage~3 examines the shortlisted candidates with full semiclassical simulations of the full multilevel system. Rectangles denote calculations, ellipses denote inputs or outputs, and dashed arrows indicate rejected or unshortlisted settings.}
\label{fig:workflow}
\end{figure*}

Figure~\ref{fig:workflow} summarizes how we screen laser settings in two stages and validate shortlisted candidates with full simulations. Along the left branch of Fig.~\ref{fig:workflow}, the workflow begins by specifying the trap configuration: when the relevant DC trap curvatures can be tuned independently, a preferred DC bias can first be selected using criteria appropriate to the target crystal, as illustrated for a three-ion zigzag crystal in the \hyperref[sec:dc-selection]{Appendix}, whereas for our planar--zigzag comparison we hold each configuration at its prescribed DC bias. For the chosen configuration, we propagate ensembles of laser-free trajectories and extract energy-dependent tables of collision rates and RF work. Together with the candidate laser settings, these precomputed inputs feed into the right branch of Fig.~\ref{fig:workflow}, where Stage~1 applies a directional optical-power sign filter, Stage~2 tests cooling against RF heating in the collision-driven reduced model and ranks surviving laser settings by predicted mean cooling time, and Stage~3 evaluates shortlisted candidates with full semiclassical simulations, as described in Sec.~\ref{sec:full-simulation}.

For our three-ion $^{40}\mathrm{Ca}^{+}$ reference system, we vary $\Delta_{397}/(2\pi)$ from $-200$ to $0\,\mathrm{MHz}$ and $\Delta_{866}/(2\pi)$ from $-30$ to $30\,\mathrm{MHz}$ in $2.5\,\mathrm{MHz}$ steps, and pair each detuning grid point with on-axis Rabi frequencies spanning $\Omega_{397}/(2\pi) = 10\text{--}80\,\mathrm{MHz}$ and $\Omega_{866}/(2\pi) = 3\text{--}39\,\mathrm{MHz}$. Combining these parameter ranges yields a candidate pool of $595{,}350$ laser settings per trap configuration.

In Stage~1, we retain only laser settings that cool every tested motional component according to the steady-state power tables of Sec.~\ref{sec:steady-state-power}. Because Stage~1 checks only the sign of each directional power rather than its cooling rate, the uncorrected steady-state tables provide an efficient initial filter. In our comparisons with time-dependent OBE calculations (Sec.~\ref{sec:power-correction}), sign discrepancies between the steady-state and OBE powers occur only at low secular energy and when the optical power is near zero. To exclude cases in which the sign of the power is ambiguous, a setting passes Stage~1 only if
\begin{equation}
\begin{aligned}
\overline P_{\alpha}^{\mathrm{ss}}
+2\,\mathrm{SEM}_{\alpha}\leq0
\label{eq:cooling_power_requiremnt}
\end{aligned}
\end{equation}

for every principal motional axis $\alpha$ and any separately tracked weakly cooled COM mode at every representative energy down to the target low-energy checkpoint, where $\mathrm{SEM}_{\alpha}$ is the standard error of the mean across trajectories. In our reference system, we enforce Eq.~(23) for the $x$ and $y$ directions, total $z$ motion, and the COM-$z$ mode down to $50\,\mathrm{mK}$. Checking components separately prevents strong cooling along one axis from masking heating or near-zero damping along another.

In Stage~2, we evaluate settings that survive Stage~1 using the collision-driven reduced model (Sec.~\ref{sec:collision-model}), which combines OBE-corrected optical powers with stochastic RF heating. To test whether a setting sustains cooling against RF heating, we compare the time required to cross each energy interval with and without RF heating. For our reference system, we partition the total secular excess energy $E_{\mathrm{R}} + E_{\mathrm{COM},z}$ into six consecutive intervals bounded by $[100.0, 70.0, 50.0, 30.0, 20.0, 10.0, 5.0]\,\mathrm{K}$. Below $5.0\,\mathrm{K}$, RF heating becomes secondary (Fig.~\ref{fig:rf-secular-energy-traces}B). Whenever a realization enters interval $j$, we also evolve that same entry state with RF collisions disabled to obtain the reference time $\tau_j^{(0)}$ required to reach the lower boundary energy of the interval. With RF heating included, the realization passes interval $j$ only if it reaches that lower boundary within an allowed cooling time of $f\,\tau_j^{(0)}$, where $f$ is a prescribed tolerance factor. We set $f=10$ for the primary screen.

Because RF heating is a stochastic effect, we repeat the calculation over $N_{\mathrm{trial}}$ sampled initial conditions and collision histories per setting ($N_{\mathrm{trial}}=300$ in our reference system) to capture its average performance. We estimate the cooling success probability as $\hat{p}_{\mathrm{success}} = N_{\mathrm{success}}/N_{\mathrm{trial}}$, where $N_{\mathrm{success}}$ is the number of realizations satisfying the complete criterion, and retain a laser setting only when $\hat{p}_{\mathrm{success}} \ge p_{\min}$ ($p_{\min}=0.95$ in our reference system). Survivors are ranked by predicted mean cooling time over the chosen energy interval ($100.0$--$5.0\,\mathrm{K}$ in our reference system).

In Stage~3, we use full semiclassical simulations of selected candidates (Sec.~\ref{sec:full-simulation}) to test whether the protocol identifies laser settings that cool the ions into a stable crystal and to assess the accuracy of the collision-driven model's cooling-time predictions.

\section{Results}\label{sec:results}

\subsection{Results of the laser-selection protocol}\label{sec:candidate-validation}

We present the outcome of each stage of the laser-selection protocol and show how successive screening criteria narrow the set of candidate settings. In Stage~1, we screened $595{,}350$ laser settings in each trap configuration using the directional cooling criterion in Eq.~\eqref{eq:cooling_power_requiremnt} for the $x$ and $y$ directions, total $z$ motion, and the COM-$z$ mode at 14 representative energies from $500.0\,\mathrm{K}$ to $50\,\mathrm{mK}$. We sampled more closely below $1.0\,\mathrm{K}$ to check whether cooling persisted as the ions approached the cutoff. This screen retained $188{,}932$ laser settings for the planar configuration and $156{,}628$ for the zigzag configuration.

\begin{figure*}[tp]
\centering
\setlength{\unitlength}{1bp}
\resizebox{.94\linewidth}{!}{%
\begin{picture}(510.236,540.260)
\put(0,310.150){\includegraphics[trim=0 5bp 0 3bp,clip]{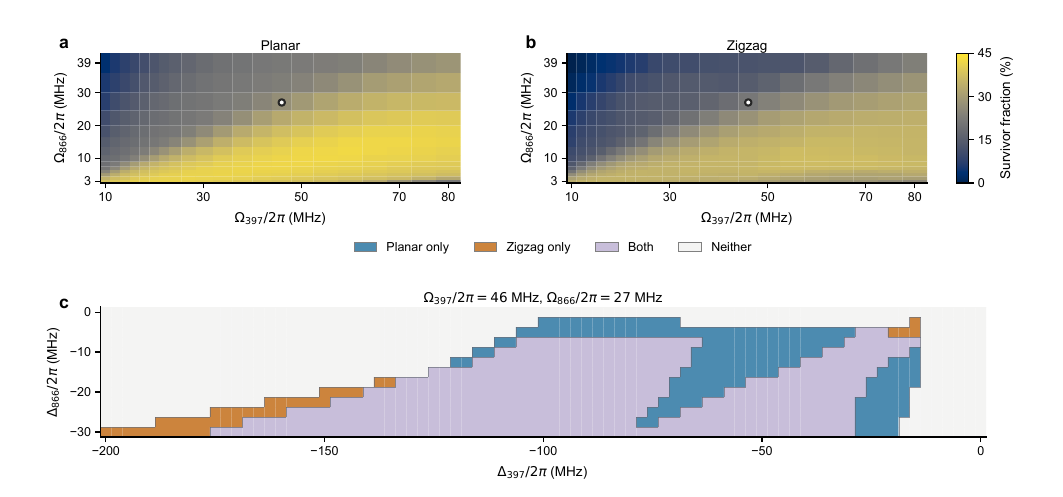}}
\put(9,0){\includegraphics[trim=9bp 8bp 0 5bp,clip]{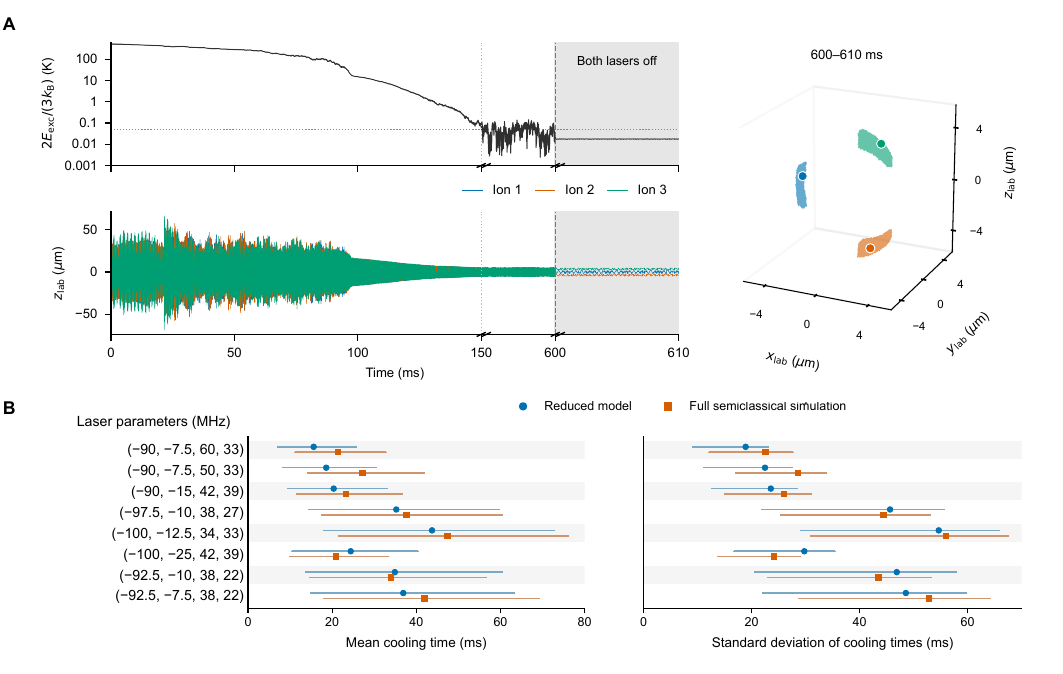}}
\put(1.5,530.25){\sffamily\bfseries\small A}
\put(1.5,300.46){\sffamily\bfseries\small B}
\put(1.5,116.21){\sffamily\bfseries\small C}
\end{picture}%
}
\caption{Candidate laser settings surviving directional screening and validation of the selection protocol. (A) Stage~1 retains settings with $\overline{P}_{\alpha}^{\mathrm{ss}}+2\,\mathrm{SEM}_{\alpha}\le 0$ for the $x$ and $y$ directions, total $z$ motion, and the COM-$z$ mode down to $50\,\mathrm{mK}$, where $\mathrm{SEM}_{\alpha}$ is the standard error of the mean. (a,b) Survivor fraction across Rabi-frequency pairs in the planar and zigzag traps, respectively, with white dots marking the Rabi-frequency pair used in (c). (c) Surviving detuning pairs at $(\Omega_{397},\Omega_{866})/(2\pi)=(46,27)\,\mathrm{MHz}$, where $546$ (planar) and $437$ (zigzag) of $2{,}025$ total pairs pass; only $\Delta_{866}/(2\pi)\le 0$ is shown because no positive-detuning pairs pass Stage~1. (B) Zigzag crystallization check for one full semiclassical simulation initialized at $500.0\,\mathrm{K}$ with $(\Delta_{397},\Delta_{866},\Omega_{397},\Omega_{866})/(2\pi)=(-37.5,-27.5,34,12)\,\mathrm{MHz}$, showing the secular excess energy $2E_{\mathrm{exc}}/(3k_{\mathrm{B}})$ with a horizontal dotted line at the $50\text{-mK}$ checkpoint (upper left) and ion positions $z_{\mathrm{lab}}$ (lower left).  Vertical lines mark time-axis compression ($150\text{--}600\,\mathrm{ms}$, dotted) and laser turn-off at $600\,\mathrm{ms}$ (dashed, shaded $600\text{--}610\,\mathrm{ms}$ expanded). Three-dimensional traces (right) confirm localization near the $xz$-plane zigzag equilibria during the $10\text{-ms}$ laser-free interval, with circles marking equilibrium positions. (C) Points show mean cooling times (left) and sample standard deviations across trajectories (right) for eight zigzag settings. Bars show $95\%$ bootstrap confidence intervals from resampling shared initial states. We use $15$ full semiclassical trajectories and $300$ reduced-model runs from the same $15$ initial states. Cooling time spans the first downward $100.0\text{-K}$ crossing to the next $5.0\text{-K}$ crossing of the Floquet excess secular energy smoothed with a $100\,\mu\mathrm{s}$ trailing average.}
\label{fig:cooling-validation}
\end{figure*}

Panels (a) and (b) of Fig.~\ref{fig:cooling-validation}A map the fraction of surviving detuning pairs across the full $(\Omega_{397},\Omega_{866})$ grid for the planar and zigzag configurations, respectively. Both configurations exhibit the same qualitative dependence on Rabi frequency: the smallest fraction of detuning pairs passed when the $397\,\mathrm{nm}$ drive was weak and the $866\,\mathrm{nm}$ drive was strong, whereas a broader range passed at higher $397\,\mathrm{nm}$ Rabi frequencies, particularly for low to intermediate $866\,\mathrm{nm}$ Rabi frequencies. At every tested pair of Rabi frequencies, however, fewer detuning pairs satisfied the criterion in the zigzag trap configuration than in the planar trap configuration. To illustrate how the surviving detuning regions compare in detail, Fig.~\ref{fig:cooling-validation}A(c) shows the representative slice at $(\Omega_{397},\Omega_{866})/(2\pi)=(46,27)\,\mathrm{MHz}$ (marked by white dots in Fig.~\ref{fig:cooling-validation}A(a,b)). Of the $2{,}025$ detuning pairs in this slice, $546$ passed for the planar configuration and $437$ for the zigzag configuration, comprising $396$ pairs that passed in both traps (purple), $150$ only in the planar trap (blue), and $41$ only in the zigzag trap (orange). Overall, the directional cooling criterion was consistently more restrictive for the zigzag configuration than for the planar configuration.

In Stage~2, most zigzag settings surviving the directional screen also overcame RF heating in the collision-driven reduced model. Only $1.17\%$, $1.54\%$, and $2.27\%$ of the $156{,}628$ candidates were rejected at thresholds $p_{\min} = 0.85$, $0.90$, and $0.95$, respectively.  The rejected settings tended to have lower Rabi frequencies and less negative 397-nm detunings, consistent with our prediction of weaker optical power in these cases. Moreover, rejections occurred disproportionately near the edge of the viable parameter space: at $p_{\min}=0.95$, the collision-driven screen excluded $6.13\%$ of candidates lying on the boundary of the Stage~1 survivor region, compared with $1.62\%$ in its interior.

Rather than testing only the top-ranked shortlist in Stage~3 of Fig.~\ref{fig:workflow}, we used full semiclassical simulations of the eight-level system to validate the simplified two-stage screening model—specifically testing whether surviving candidates across the viable parameter space reliably cool the ions into a stable zigzag crystal. To this end, we tested 20 laser settings that passed both screens, chosen to span a range of predicted cooling times and laser parameters. The detunings $\Delta_{397}/(2\pi)$ and $\Delta_{866}/(2\pi)$ ranged from $-157.5$ to $-37.5\,\mathrm{MHz}$ and from $-27.5$ to $-2.5\,\mathrm{MHz}$, respectively. The corresponding Rabi frequencies $\Omega_{397}/(2\pi)$ and $\Omega_{866}/(2\pi)$ ranged from $14$ to $70\,\mathrm{MHz}$ and from $12$ to $39\,\mathrm{MHz}$. For most of these 600 full simulations (30 per setting) starting at $500.0\,\mathrm{K}$, the ions cooled below the $50\,\mathrm{mK}$ checkpoint within $600\,\mathrm{ms}$ and retained an ordered zigzag geometry for $10\,\mathrm{ms}$ after both lasers were switched off. Figure~\ref{fig:cooling-validation}B illustrates one selected trajectory at $(\Delta_{397},\Delta_{866},\Omega_{397},\Omega_{866})/(2\pi)=(-37.5,-27.5,34,12)\,\mathrm{MHz}$. In the upper-left panel, the secular excess energy $2E_{\mathrm{exc}}/(3k_{\mathrm{B}})$ drops sharply from $500.0\,\mathrm{K}$ to below the $50\,\mathrm{mK}$ checkpoint during cooling. Correspondingly, the lower-left panel shows the large initial vertical excursions in $z_{\mathrm{lab}}$ collapsing as the ions cool, before settling into three distinct, nearly constant vertical positions once both lasers are switched off at $600\,\mathrm{ms}$. Finally, the three-dimensional trajectories during the $600\text{--}610\,\mathrm{ms}$ laser-free interval (right panel) confirm that the ions remain tightly localized near their $xz$-plane pseudopotential equilibria, demonstrating the formation of a stable zigzag crystal.

Having verified that screened settings reliably form stable zigzag crystals, we next assessed how accurately the reduced collision-driven model predicts cooling times over the collision-active interval from $100.0$ to $5.0\,\mathrm{K}$. Figure~\ref{fig:cooling-validation}C compares the reduced model against full simulations for eight zigzag laser settings, showing the mean cooling time in the left panel and the standard deviation across trajectories in the right panel. Across these eight settings, the median absolute relative error of the reduced model with respect to the full simulations was $12.4\%$ for the mean cooling time and $8.8\%$ for the standard deviation, and the $95\%$ bootstrap confidence intervals of the two methods overlap closely in both panels. This agreement confirms that the reduced model captures both the average cooling timescale and its trajectory-to-trajectory spread accurately enough to support the second-stage ranking of candidate laser settings.

\subsection{Trap-configuration dependence of energy transfer mechanisms}\label{sec:configuration}

To determine how transitioning from the planar to the zigzag geometry alters the balance between RF heating and optical cooling, we compare the decoupled RF-heating and optical-cooling powers of the two configurations across secular energies using the perturbative metrics of Sec.~\ref{sec:optimization}.

\subsubsection{RF heating across configurations}\label{sec:rf-comparison}

To compare RF heating between the planar and zigzag configurations, we examine pair collision rates $\Gamma_{ij}$, mean signed RF work per collision $\langle W\rangle$, and mean net RF heating powers extracted in Sec.~\ref{sec:rf-heating}. Among these observables, the clearest configuration dependence appears in the collision rate, with every ion pair colliding more frequently in the zigzag trap than in the planar trap at all representative energies where collisions were detected. The zigzag-to-planar ratio of $\Gamma_{\mathrm{coll}}$ grew as secular energy decreased, rising from $1.35$--$1.49$ across $40.0$--$320.0\,\mathrm{K}$ to $1.82$ at $20.0\,\mathrm{K}$ and $2.24$ at $5.0\,\mathrm{K}$ (top panel of Fig.~\ref{fig:RF_heating}B).

Because the mean net RF heating power scales approximately as $\Gamma_{\mathrm{coll}}\langle W \rangle$, the effect of the higher zigzag collision rate on net RF heating also depends on the signed RF work $W$ per collision. Over the representative energies from approximately $5$ to $80\,\mathrm{K}$, the standard deviations of $W$ in the two configurations differed by at most $12\%$ relative to the planar values (shaded bands in the upper of the two middle panels of Fig.~\ref{fig:RF_heating}B). The sample mean of $W$ was lower in the zigzag configuration than in the planar configuration at seven of the eight energies with detected collisions, with an absolute difference below $3\,\mu\mathrm{eV}$ at each energy.

Consequently, because this slightly smaller, and statistically overlapping, mean work per encounter offset the higher collision rate, the mean net RF heating power showed no consistent enhancement in either configuration (Fig.~\ref{fig:RF_heating}B, bottom). The higher collision rate was therefore the clearest configuration dependence in the RF-heating comparison. In individual realizations, however, the higher collision rate in the zigzag trap may increase the likelihood of successive collisions with positive RF work occurring within a short time interval. The accumulated RF work can then exceed the energy removed by Doppler cooling over the same interval, temporarily reversing the cooling process.

\subsubsection{Optical cooling across configurations}\label{sec:optical-comparison}

We used the energy-resolved directional power tables built in Sec.~\ref{sec:steady-state-power} for both traps to compare how optical cooling varies across trap configurations.

We first compared the sign of the directional optical power in the two configurations at identical laser settings, using the nonpositive power condition in Eq.~\eqref{eq:cooling_power_requiremnt}. As reported in Sec.~\ref{sec:candidate-validation}, fewer laser settings maintained negative power across all components from $500\,\mathrm{K}$ to $50\,\mathrm{mK}$ in the zigzag trap ($156{,}628$) than in the planar trap ($188{,}932$). Among settings that yielded reliably negative power across all motional components in the planar trap but not in the zigzag trap, more than $90\%$ lacked reliably negative power for total $z$ motion. The two configurations thus differed primarily in their cooling dynamics along the $z$ axis. Extending the comparison from $50\,\mathrm{mK}$ to $16.23\,\mathrm{mK}$ markedly sharpened this contrast: $93.4\%$ of the planar settings ($176{,}510$) still maintained reliably negative power across all components, compared to only $0.40\%$ of the zigzag settings ($632$). Among the zigzag settings that no longer sustained cooling over this lower energy range, $99.8\%$ ($155{,}736$ of $155{,}996$) no longer met the cooling criterion for total $z$ motion.

Even among settings that cooled both configurations, the optical cooling power along $z$ was systematically weaker in the zigzag trap configuration. Figure~\ref{fig:zigzag-comparison}A shows the zigzag-to-planar ratios of the steady-state optical cooling power magnitudes across shared passing settings for motion along $x$ and $y$ (left panel) and for the total motion along $z$ and its COM component (right panel). For the $x$ and $y$ directions, median ratios lay on both sides of unity across energies, clustering tightly near unity at high secular energies ($40\text{--}160\,\mathrm{K}$) and broadening at lower energies, which indicates that there is no systematic horizontal cooling advantage for either trap configuration. By contrast, median ratios for both the total motion along $z$ and the COM-$z$ mode remained below unity at every sampled energy and declined further toward low energies, demonstrating consistently weaker cooling along $z$ in the zigzag trap configuration. Evaluating the cooling power with the time-dependent OBEs over $40$ randomly chosen shared settings reproduced this deficit for both the total motion along $z$ (top panel of Fig.~\ref{fig:zigzag-comparison}B) and the COM-$z$ mode (bottom panel of Fig.~\ref{fig:zigzag-comparison}B) across all three tested energies, with the suppression particularly pronounced for the COM-$z$ mode at $1.0\,\mathrm{K}$ and $105\,\mathrm{mK}$. To verify that this difference arises from trap geometry rather than a specific ensemble history, both panels of Fig.~\ref{fig:zigzag-comparison}B compare the original trajectory ensembles against freshly sampled ensembles. Median zigzag-to-planar ratios remained well below unity for both ensembles at every tested energy, confirming that weak $z$ cooling persists when finite internal relaxation times are included and is robust across trajectory realizations.

Taken together, these sign and magnitude comparisons show that the two configurations differ primarily in cooling along $z$. Fewer laser settings yield reliably negative power along $z$ in the zigzag configuration, especially at low secular energies. Even settings that cool both configurations generally provide weaker damping of the total motion along $z$ and of the COM-$z$ mode in the zigzag configuration.

\subsubsection{Manifestation in full coupled dynamics}

\begin{figure*}[tp]
\centering
\includegraphics[width=.98\linewidth,height=.885\textheight,keepaspectratio]{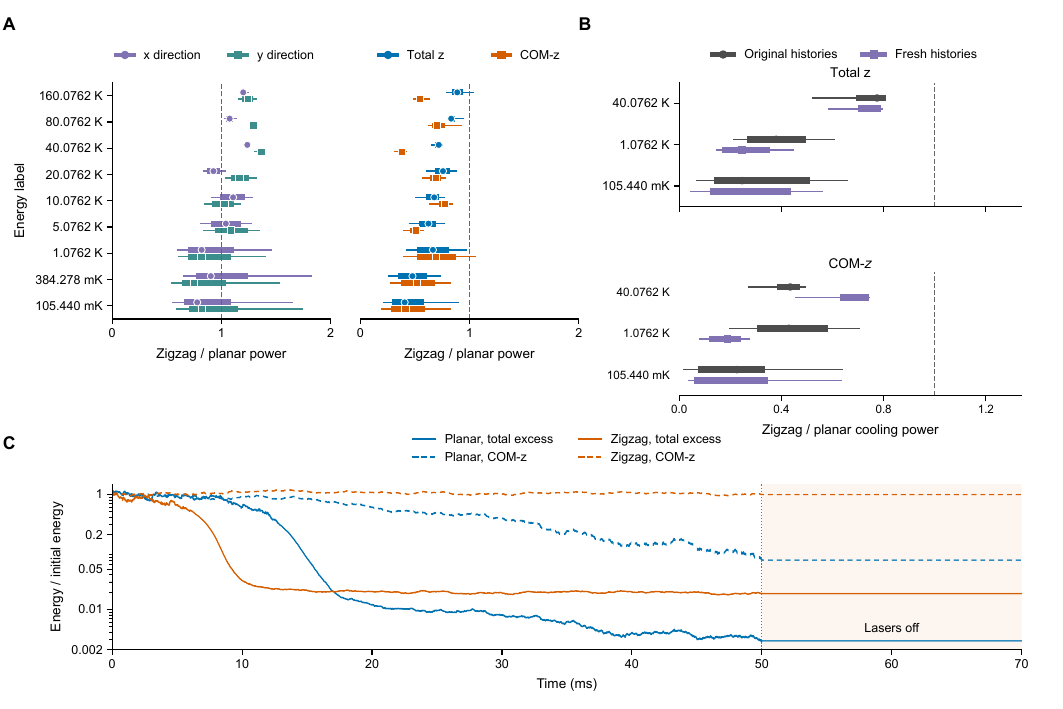}
\caption{Directional cooling and center-of-mass damping in the planar and zigzag trap configurations. (A) Ratios of steady-state cooling-power magnitudes $|P_{\mathrm{zigzag}}|/|P_{\mathrm{planar}}|$ for the $x$ and $y$ directions (left) and for total $z$ motion and the COM-$z$ mode (right), across shared passing settings. (B) Corresponding cooling-power magnitude ratios from time-dependent optical Bloch equation (OBE) calculations for total $z$ motion (top) and the COM-$z$ mode (bottom) across $40$ randomly selected shared settings, comparing the original trajectory ensembles from (A) with freshly sampled ensembles ($40$ trajectories per geometry and energy, with the $40.0\text{-K}$ zigzag trajectories matched to the original COM-$z$ motion). In (A,B), only settings with negative mean power in both traps enter each ratio; symbols mark medians, thick and thin bars span the 25th--75th and 10th--90th percentiles, respectively, and vertical dashed lines mark equal power (ratios below unity indicate weaker zigzag cooling). (C) Secular excess energy (solid) and COM-$z$ energy (dashed) in one full semiclassical realization per configuration. Each energy is normalized to its own initial value. Both configurations use the same initial state and laser setting $(\Delta_{397},\Delta_{866},\Omega_{397},\Omega_{866})/(2\pi)=(-62.5,-5,14,27)\,\mathrm{MHz}$. The excess energy is $E_{\mathrm{sec}}-E_{\mathrm{eq}}$, with $E_{\mathrm{eq}}$ evaluated for each configuration. The shaded interval from $50$ to $70\,\mathrm{ms}$ shows the zigzag simulation with both lasers off. For comparison, we extend the planar curves to $70\,\mathrm{ms}$ by holding their $50\,\mathrm{ms}$ values fixed.}\label{fig:zigzag-comparison}

\end{figure*}

Figure~\ref{fig:zigzag-comparison}C compares one planar and one zigzag trajectory obtained from full semiclassical simulations with the same initial motional state and laser setting, $(\Delta_{397},\Delta_{866},\Omega_{397},\Omega_{866})/(2\pi)=(-62.5,-5,14,27)\,\mathrm{MHz}$. For each configuration, we track the total secular excess energy $E_{\mathrm{exc}}$ and the vertical center-of-mass energy $E_{\mathrm{COM},z}$. We normalize each energy to its initial value to compare the fractional energy loss of the COM-$z$ mode with that of the entire system. In the planar configuration, both energies decrease over $50\,\mathrm{ms}$, with $E_{\mathrm{exc}}$ falling to approximately $0.003$ of its initial value and $E_{\mathrm{COM},z}$ falling to $0.07$. In the zigzag configuration, by contrast, rapid cooling of the remaining motional modes around $8\,\mathrm{ms}$ lowers $E_{\mathrm{exc}}$ to a plateau near $0.02$ of its initial value, whereas $E_{\mathrm{COM},z}$ remains near $0.98$ of its initial value at $50\,\mathrm{ms}$. Because the COM-$z$ mode carries approximately $2\%$ of the initial excess energy in this realization, that uncooled COM-$z$ energy accounts directly for the $0.02$ plateau in $E_{\mathrm{exc}}$. After $50\,\mathrm{ms}$ of cooling, the secular excess energies correspond to $0.102\,\mathrm{K}$ and $0.657\,\mathrm{K}$ in the planar and zigzag configurations, respectively. Switching off both lasers in the zigzag simulation from $50$ to $70\,\mathrm{ms}$ leaves both $E_{\mathrm{exc}}$ and $E_{\mathrm{COM},z}$ flat, confirming that this persistent plateau reflects undamped COM-$z$ motion rather than laser-driven heating. These matched trajectories illustrate how weak cooling of the COM-$z$ mode can limit overall cooling in the zigzag trap.

\section{Discussion}\label{sec:discussion}
In this section, we examine the physical origins of the energy- and configuration-dependent trends in RF heating and optical cooling reported in Sec.~\ref{sec:configuration}, and we then discuss the limitations of our modeling approach and directions for future work.
\subsection{Physical mechanisms of configuration dependence}

\subsubsection{Orbital-volume scaling of collision rates}

As Fig.~\ref{fig:RF_heating}B shows, the zigzag collision rate exceeds the planar rate at every representative energy at which collisions were detected. At each nominal initial secular energy, we vary only the DC bias between the two configurations, keeping the RF drive and pinning potential fixed. This configuration dependence of the collision rate in the RF heating model can be understood in terms of the volume accessible to the ions between encounters, which depends on the trap confinement at a given secular energy. For approximately harmonic secular motion with comparable energy partition, the characteristic extent along axis $\alpha$ scales as $A_\alpha\propto\sqrt{E_\alpha}/\omega_\alpha$. The volume sampled by the motion therefore scales as $V_{\mathrm{orb}}\propto\sqrt{E_xE_yE_z}/(\omega_x\omega_y\omega_z)$~\cite{vanMourik2022}. In the zigzag trap, stronger confinement along $x$ and $y$ results in stronger three-dimensional confinement and a smaller available volume, even though confinement along $z$ is weaker. Because the relative ion speed $v_{\mathrm{rel}}$ and the effective encounter cross section $\sigma$ set by $U_c$ depend weakly on the trap frequencies at high energy, the encounter scaling $\Gamma_{\mathrm{coll}}\sim\sigma v_{\mathrm{rel}}/V_{\mathrm{orb}}$~\cite{Schowalter2016,vanMourik2022} implies that the collision rate scales inversely with the available volume, giving $\Gamma_{\mathrm{zigzag}}/\Gamma_{\mathrm{planar}}\simeq V_{\mathrm{planar}}/V_{\mathrm{zigzag}}=(\omega_x\omega_y\omega_z)_{\mathrm{zigzag}}/(\omega_x\omega_y\omega_z)_{\mathrm{planar}}\simeq 1.43$. Our RF heating analysis of the laser-free trajectories gives collision-rate ratios of $1.35$--$1.49$ at the four sampled initial-energy labels from $40.0$ to $320.0\,\mathrm{K}$. The theoretical prediction lies within the $95\%$ bootstrap interval at each energy, which validates the volume interpretation of this difference in collision rates.

At $5.0\,\mathrm{K}$, the ratio rises to $2.24$ [$1.75,\,2.87$], indicating that orbital volume alone underestimates the enhancement at the lower end of the collision-active regime. Because the orbital-volume estimate assumes single-ion trajectories unaffected by mutual repulsion, this additional enhancement reflects Coulomb modification of the accessible phase space when $E_{\mathrm{exc}}\approx 0.65\,\mathrm{meV}$ becomes comparable to $U_c=0.5\,\mathrm{meV}$. Stronger three-dimensional confinement keeps ions in the zigzag trap closer on average relative to the encounter threshold $U_c$, amplifying the rate contrast beyond pure harmonic volume scaling. %

This volume-based argument may also help explain why the collision rate varies nonmonotonically with secular excess energy $E$ in both trap configurations. Increasing the energy makes close approaches against Coulomb repulsion more accessible, while also increasing the volume occupied by the orbits. At sufficiently high energies, if the energy partition remains comparable and the cross section for two ions to come within the collision distance is approximately constant, $V_{\mathrm{orb}}\propto E^{3/2}$, $v_{\mathrm{rel}}\propto E^{1/2}$, and the collision rate scales as $\Gamma_{\mathrm{coll}}\sim\sigma v_{\mathrm{rel}}/V_{\mathrm{orb}}\propto E^{-1}$~\cite{Schowalter2016,vanMourik2022}. These competing effects can produce a maximum in the collision rate at intermediate energies, consistent with the peak observed near $20.0\,\mathrm{K}$ in both traps. From $40.0$ to $80.0\,\mathrm{K}$, the measured rates fall to $0.70$ (planar) and $0.69$ (zigzag) of their $40.0\,\mathrm{K}$ values. This change is of the same order as the $E^{-1}$ prediction of $0.50$. By contrast, the RF work per collision does not follow this orbital-volume scaling, and its distribution is similar in the planar and zigzag configurations at the same RF drive frequency and amplitude (Fig.~\ref{fig:RF_heating}B). The peak in the collision rate near $20\,\mathrm{K}$ also motivates further investigation of how finite trap depth affects ion retention during Doppler cooling in miniaturized Paul traps.

\subsubsection{Micromotion suppression of zigzag vertical cooling}
For a given laser setting, the optical cooling power varies strongly and nonmonotonically with secular energy in both trap configurations. As defined in Eq.~\eqref{eq:effective_laser_parameters}, the effective detuning experienced by ion $i$ from laser $\ell$ is $\Delta_{\ell i}^{\mathrm{eff}}(t) = \Delta_\ell - \mathbf{k}_\ell \cdot \mathbf{v}_{i,\mathrm{lab}}(t)$. Different secular energies change the range of Doppler shifts sampled along the trajectories. For a red-detuned beam, motion with a specific velocity toward the beam can bring the effective detuning close to resonance and create a strong optical response. Different laser detunings therefore favor different velocities and hence give optimal detunings at different energies. Far from a near-resonant feature, scattering and cooling can be weak. At very high energy, rapid motion may leave the ion near a favorable spectral region for only a small fraction of its trajectory. At low secular energy, the secular velocity amplitude decreases, reducing both the Doppler asymmetry and the secular work per photon, even when the optical scattering rate remains appreciable. These effects give rise to energy-dependent cooling power and to different cooling curves for different detunings. Because the optimal energy is governed primarily by velocity-dependent Doppler shifts and dark resonances in the eight-level response rather than the trap geometry~\cite{Wesenberg2007,Kato2023}, the same laser setting achieves its greatest cooling power at the same secular energy in both trap configurations (Fig.~\ref{fig:RF_heating}C).

The inefficient cooling in the zigzag configuration along $z$ is connected to the distinction between the full velocity that sets the Doppler shift and the secular velocity that affects changes in secular energy. Based on Eqs.~\eqref{eq:effective_laser_parameters} and~\eqref{eq:directional_steady_state_power}, when micromotion supplies part of the Doppler shift, a near-resonant ion may have a small secular velocity along $z$, or even one directed along the 866-nm beam rather than opposing it. The force can then remove less secular energy, or add energy, even if scattering is appreciable~\cite{Wesenberg2007,Kato2023}. To test this interpretation by isolating the effects of fast micromotion on cooling power, for the two representative laser settings of Fig.~\ref{fig:RF_heating}C, we recalculated the eight-level steady-state optical power along the same simulated laser-free trajectories after removing all, half, or none of the micromotion contribution to the 866-nm Doppler shift.
\begin{equation}
\begin{gathered}
\Delta_{866,i}^{\mathrm{eff}}(a)
= \Delta_{866}
- k_{866,z}\left(v_{i,z}^{\mathrm{sec}}
+ a\,v_{i,z}^{\mathrm{micro}}\right), \\
a \in \left\{0,\tfrac{1}{2},1\right\}.
\end{gathered}
\end{equation}
At $40.0\,\mathrm{K}$, restoring the full micromotion contribution to the 866-nm Doppler shift reduced the zigzag-to-planar ratio of mean $z$-cooling magnitudes from $1.02$ to $0.77$ for $(-135,-15,20,3)\,\mathrm{MHz}$ and from $1.02$ to $0.78$ for $(-27.5,-7.5,14,4)\,\mathrm{MHz}$ (settings are given in the order $(\Delta_{397},\Delta_{866},\Omega_{397},\Omega_{866})/(2\pi)$). Retaining half the micromotion contribution gave an intermediate ratio at both settings, and restoring the full contribution reduced the cooling magnitude in both configurations at each setting. This test shows that micromotion-induced modulation of the 866-nm detuning can contribute to weaker $z$ cooling in the zigzag trap.

The larger $z$-direction micromotion in the zigzag configuration is caused by separate mechanisms in different energy ranges. At high secular energy, weaker vertical confinement in the zigzag trap allows ions at a given directional secular energy $E_z$ to travel farther from the RF null, increasing the harmonic secular amplitude $A_z=\sqrt{2E_z/m}/\omega_z$ by a factor of $1.50$ relative to the planar trap. In leading order, the RF micromotion velocity over such an orbit reaches a peak amplitude of $|q_z|\Omega_{\mathrm{RF}}A_z/2$, where $q_z$ is the Mathieu stability parameter along $z$~\cite{Berkeland1998}. Because both configurations share the same RF drive frequency and voltage, they have the same $\Omega_{\mathrm{RF}}$ and $q_z$, so the larger secular amplitude in the zigzag configuration produces a proportionally larger micromotion velocity. Because this absolute micromotion velocity depends on $E_z$, we compare the two traps across energies using the dimensionless ratio of mean-square micromotion velocity to mean-square secular velocity along $z$, which directly measures how strongly micromotion competes with secular motion in the $866\text{-nm}$ Doppler shift. In the harmonic-secular approximation, this ratio is
\begin{equation}
\eta_z \equiv \frac{\langle (v_{i,\mathrm{lab},z} - v_{i,z}^{\mathrm{sec}})^2 \rangle}{\langle (v_{i,z}^{\mathrm{sec}})^2 \rangle}
\simeq \frac{q_z^2 \Omega_{\mathrm{RF}}^2 A_z^2 / 16}{\omega_z^2 A_z^2 / 2}
= \frac{q_z^2 \Omega_{\mathrm{RF}}^2}{8\omega_z^2}.
\label{eq:eta_z}
\end{equation}
Here $A_z^2$ cancels, leaving an energy-independent quantity that increases in the zigzag trap strictly through its $\omega_z^{-2}$ dependence. Across representative secular energies from $40$ to $320\,\mathrm{K}$, trajectory calculations give mean values of $\eta_z$ ranging from $1.00$ to $1.03$ in the planar trap and from $2.27$ to $2.45$ in the zigzag trap, closely matching the respective predictions of $1.00$ and $2.26$ by Eq.~\eqref{eq:eta_z}.

At low secular energy, the outer zigzag ions remain displaced at $z_{i,\mathrm{eq}} \approx \pm 3.68\,\mu\mathrm{m}$ from the $z=0$ RF null, whereas the planar equilibrium lies in that $z=0$ plane [Fig.~\ref{fig:trap-geometry}(b)]. As shown in Figs.~\ref{fig:trap-geometry}(e) and~\ref{fig:trap-geometry}(h), this displacement produces much larger $z$ micromotion in the zigzag crystal; the leading RF displacement $A_{\mu,i,z} \simeq |q_z z_{i,\mathrm{eq}}|/2$ predicts a root-mean-square $z$ micromotion speed of $23.62\,\mathrm{m\,s^{-1}}$ across the three zigzag ions, close to $23.65\,\mathrm{m\,s^{-1}}$ in the $16.23\,\mathrm{mK}$ trajectories. Unlike the high-energy regime where $\eta_z$ remains nearly constant, this equilibrium-offset micromotion does not vanish as the crystal cools: its $\approx 27\,\mathrm{MHz}$ Doppler shift on the $866\text{-nm}$ transition overwhelms the $\sim 1\,\mathrm{MHz}$ secular Doppler scale at $16.23\,\mathrm{mK}$ and disrupts the force--velocity correlation needed for net $z$ damping. This persistent micromotion provides a plausible explanation for the loss of vertical damping in the zigzag trap at low secular energy. As reported in Sec.~\ref{sec:optical-comparison}, lowering the cutoff from $50$ to $16.23\,\mathrm{mK}$ left $93.4\%$ of planar settings cooling all components but reduced the zigzag fraction to $0.40\%$, with $99.8\%$ of the lost zigzag settings failing the criterion for total $z$ motion.

Therefore, although the optical power depends on correlations in the full eight-level response to both lasers as the motional state varies, these calculations support stronger $z$ micromotion as one contributor to the weaker $z$ cooling predicted for the zigzag configuration.

\subsection{Model limitations and outlook}\label{sec:limitations}

Throughout this study, we approximate the external trapping potential by retaining terms through second order in its spatial expansion. This approximation is most consequential at high secular energies, where the ions travel farthest from the trap center. If the curvature of the trapping potential varies appreciably over these excursions, the oscillation frequencies become amplitude dependent~\cite{Home2011Anharmonic}, and the volume sampled by the ions may differ from that predicted by the quadratic model. Trap anharmonicities can also couple the center-of-mass motion to the internal vibrational modes of the crystal. Assessing the accuracy of the predicted high-energy encounter rates and RF heating therefore requires comparing the model with a field map of the actual trap over the region sampled by the ions.

The screening model includes optical cooling and RF heating but omits motional heating from spontaneous-emission recoil. Recoil is most relevant near the low-energy end of the scan (Sec.~\ref{sec:recoil}), where we detected no collisions but recoil can offset weak optical cooling along $z$. Extending the recoil estimate to the entire scan with our trajectory-based method would require solving the time-dependent optical Bloch equations along the sampled trajectories for every laser setting and representative energy. Although full semiclassical simulations capture recoil for shortlisted candidates, developing a computationally efficient way to estimate recoil heating across the parameter grid would allow low-energy recoil to be incorporated directly into the initial screening stages.

The precomputed steady-state force table in Sec.~\ref{sec:steady-state-power} is constructed for fixed laser polarizations, which determine the relative couplings between Zeeman sublevels and thus influence optical pumping and dark-state formation. Changing the polarization of either beam therefore requires recalculating the table across the full parameter grid of detunings and Rabi frequencies at substantial computational cost. Developing a more efficient way to evaluate the optical force across polarization states would allow beam polarizations to be optimized alongside detunings and Rabi frequencies to further improve cooling performance.

In addition, the reduced collision-driven model in Sec.~\ref{sec:collision-model} draws single-encounter RF work from a Gaussian distribution [Eq.~\eqref{eq:collision_energy_update}], whereas empirical RF-work distributions can exhibit non-Gaussian tails~\cite{vanMourik2022}. Although Fig.~\ref{fig:cooling-validation}C confirms accurate cooling-time predictions for the tested zigzag settings, sampling directly from the empirical collision-work distributions would be a straightforward extension in regimes dominated by rare, large-kick encounters.

More broadly, adapting this workflow to other trap configurations and optical setups requires two conditions to hold across the regime of interest. First, optical cooling and RF heating must remain weak perturbations over each short sampling interval so that laser-free trajectories remain representative of the motional dynamics at that energy. Second, the correction for the finite internal-state response time, whether implemented as a compact surrogate or a direct low-dimensional table, must remain accurate across the relevant energies and laser parameters. Both conditions can be tested directly using short trajectory ensembles and optical calculations tailored to the confinement, beam directions, and polarizations of a new apparatus.

\section{Conclusion}\label{sec:conclusion}

We have developed a general short-time perturbative framework and multistage selection protocol to analyze Doppler cooling from hot ion clouds to Coulomb crystals in RF Paul traps, and applied them to a three-ion $^{40}\mathrm{Ca}^{+}$ surface-trap system under restricted vertical optical access. By assuming that secular energy changes remain small over short sampling intervals, the framework evaluates RF heating and directional optical cooling independently across the planar and zigzag configurations. Both steady-state force estimates and solutions of the time-dependent optical Bloch equations identify systematically weaker cooling of total $z$ motion and the COM-$z$ mode, to which enhanced vertical micromotion contributes, as the primary cooling limitation of the zigzag configuration compared with the planar baseline. For RF heating, the ensemble-averaged power is not consistently larger in either configuration, although higher ion-pair collision rates in the zigzag trap can still impede cooling in individual realizations.

Building on the collision-based description of van Mourik \textit{et al.}~\cite{vanMourik2022}, we combined these decoupled optical cooling powers and pairwise RF-heating statistics in a reduced collision-driven model. Across the tested laser settings, the predicted mean cooling times and trajectory-to-trajectory spreads from $100.0$ to $5.0\,\mathrm{K}$ agreed closely with full simulations, providing indirect support for the underlying short-time perturbative approximation. We incorporated this model alongside directional optical screening into the multistage selection protocol to search a broad laser parameter space efficiently. Full eight-level simulations across $20$ selected settings ($600$ trajectories in total) confirmed that settings chosen by the selection protocol reliably cool three initially hot ions into an ordered zigzag crystal that remains localized after the lasers are switched off, establishing the formation of a stable zigzag crystal.

The broader methodological value of this study lies in pairing separate mechanism analysis with an efficient selection protocol. Evaluating directional optical forces and collision-induced RF heating independently clarifies which energy-transfer mechanism limits cooling across trap geometries or causes a setting to fail, while the selection protocol enables broad searches for viable cooling schemes without requiring full semiclassical simulations at every setting. Although demonstrated here for three-ion planar and zigzag configurations, this combined framework can be adapted to other trapped-ion crystal geometries and constrained optical setups provided the conditions in Sec.~\ref{sec:limitations} are met. It therefore provides a practical strategy both for diagnosing configuration-dependent heating and cooling mechanisms and for designing viable Doppler-cooling schemes. This approach may be particularly useful for trapped-ion quantum simulation and computation experiments.

\begin{acknowledgments}
We thank Yu-Lung Tang for his contributions to this work. We acknowledge support from the U.S. Department of Energy under project~DE-SC0026637.
\end{acknowledgments}

\appendix*
\section{Optimization of DC trapping potentials}\label{sec:dc-selection}
\renewcommand{\theequation}{A\arabic{equation}}

In the planar--zigzag comparison, we optimize the laser parameters at a fixed DC bias for each trap configuration. When the DC bias can also be varied, it provides a way to control both the equilibrium crystal geometry and the orientation of the principal motional axes relative to the 397-nm cooling beam. Here we give criteria for selecting a DC setting that supports a stable three-ion zigzag crystal and provides sufficient beam projection along each principal axis. The search is restricted to experimentally accessible settings because the $xz$ and $yz$ curvatures of the DC potential cannot be adjusted independently in our apparatus.

The first criterion specifies the confinement anisotropy required for a stable zigzag crystal:

\begin{equation}
\begin{gathered}
\omega_1^2>0,\qquad
1.01\leq\frac{\omega_2^2}{\omega_1^2}<\frac{12}{5},
\qquad
\frac{\omega_3^2}{\omega_2^2}\geq1.01.
\end{gathered}
\label{eq:dc-selection-constraints}
\end{equation}

Here the secular frequencies are ordered from weakest to strongest. The frequency-ratio constraints select the pinned zigzag regime with margins against degeneracy.

To ensure that the 397-nm laser efficiently cools all principal motional directions, we define a projection threshold to exclude principal directions with insufficient direct optical access.
\begin{equation}
\bigl|\hat{\mathbf{e}}_\alpha\cdot\hat{\mathbf{k}}_{397}\bigr|^2
\geq 0.02 \quad (\alpha=1,2,3).
\label{eq:dc-selection-constraints_02}
\end{equation}
Here $\hat{\mathbf{k}}_{397}$ is the unit vector along the propagation
direction of the 397-nm cooling beam, taken along the model's $x$ axis
in this DC-bias scan.

Given the previous two requirements, we search efficiently by fixing the diagonal DC coefficients and varying the desired axis orientation, then reconstructing the required off-diagonal coefficients. To ensure a real, noncollinear zigzag configuration, we verify that the residual trap-plus-Coulomb force vanishes within numerical tolerance and require all nine eigenvalues of the full collective-motion Hessian to be positive.

We favor configurations that remain localized under greater residual excitation. Using the harmonic displacement covariance calculated from the inverse Hessian, we define a directional localization threshold by
\begin{equation}
\begin{aligned}
L_\alpha^2(T)
&=\frac{1}{3}\sum_{i<j}
\frac{
\left\langle
[(\delta\mathbf r_i-\delta\mathbf r_j)
\cdot\hat{\mathbf e}_\alpha]^2
\right\rangle_T
}{
|\mathbf r_i^{(0)}-\mathbf r_j^{(0)}|^2
},\\
L_\alpha(T_{\mathrm{th},\alpha})&=0.10.
\end{aligned}
\label{eq:dc-localization-criterion}
\end{equation}
We rank configurations by their minimum directional threshold.

\nocite{Leibfried2003,Dalibard1992,PlenioKnight1998,Kramer2018QuantumOptics}
\bibliographystyle{apsrev4-2}
\bibliography{references}

\end{document}


\begin{center}{\large\bfseries Supplemental Material for\\ Decoupled numerical modeling of cloud-to-crystal Doppler cooling in Paul traps\par}\smallskip Zhenkai Fu, Kento Taniguchi, Jiarui Liu, Jost Reelsen, and Hartmut H\"affner\end{center}  \begin{figure}[H] \centering \includegraphics[width=\linewidth]{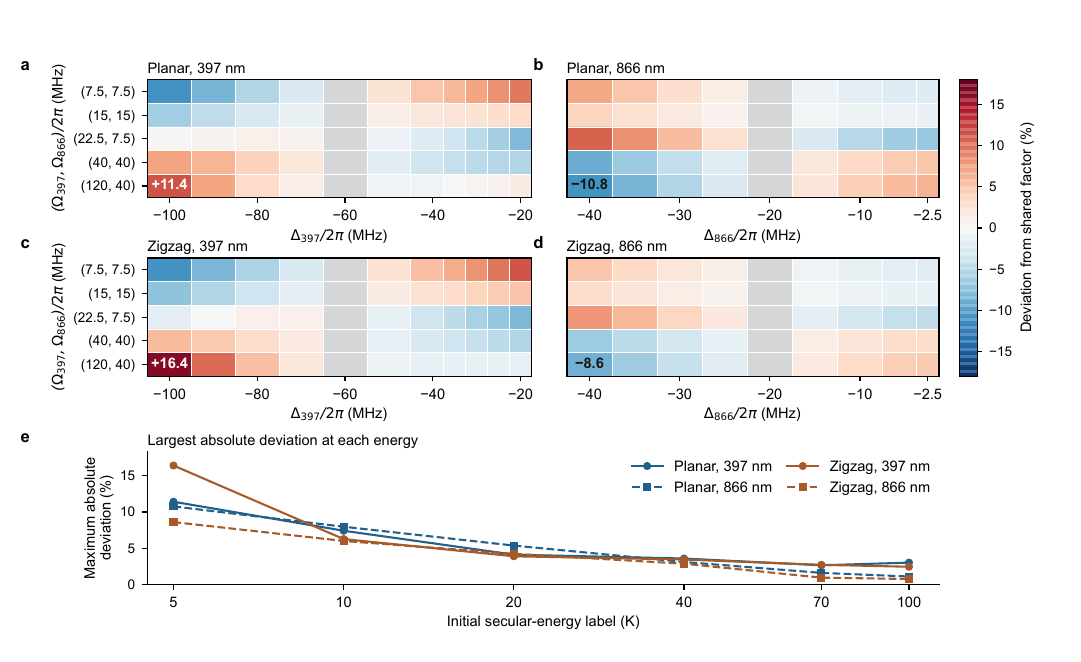} \caption{\textbf{Residual dependence of the detuning factors on the Rabi frequencies.} (a--d) Percent deviation $100[(C_P/B)/D_\ell-1]$ at the $5\,\mathrm{K}$ secular-energy label, where we observed the largest deviations. Each row corresponds to a Rabi-frequency pair, $(\Omega_{397},\Omega_{866})/2\pi$, and each column to one sampled detuning, with the other laser held at its reference detuning. At each energy and detuning, $D_\ell$ is the geometric mean of $C_P/B$ over the five pairs. Gray columns mark the reference detunings, where the normalized ratios equal unity by construction. Signed values identify the largest absolute deviation in each panel. (e) Maximum absolute deviation from $D_\ell$ across the five Rabi pairs and all off-reference detunings at each of the six sampled energies. Lines guide the eye between samples.} \label{fig:detuning_residuals} \end{figure}
\begin{figure}[H]
\centering
\includegraphics[width=.98\linewidth]{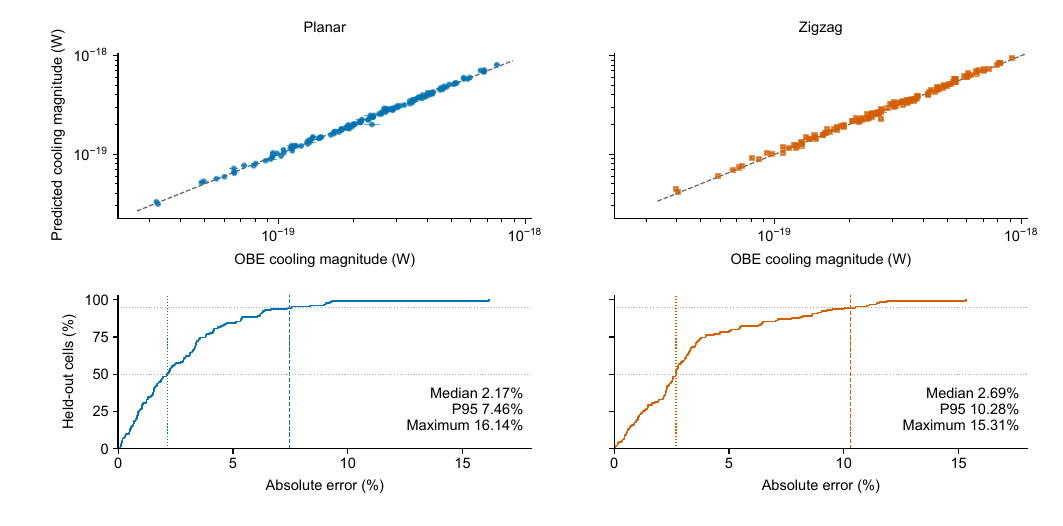}
\caption{\textbf{Held-out validation of the corrected total cooling power.} Columns show planar (left) and zigzag (right) results from 130 held-out combinations of initial energy and laser parameters per geometry, each evaluated on ten trajectories independent of the correction fit. Top: corrected steady-state prediction versus time-dependent optical Bloch equation (OBE) power, both shown as cooling magnitudes. Horizontal bars show the standard error of the OBE mean, and the diagonal indicates equality. Bottom: cumulative fraction of test conditions as a function of absolute relative error, $\lvert\overline P_{\mathrm{pred}}-\overline P_{\mathrm{OBE}}\rvert/\lvert\overline P_{\mathrm{OBE}}\rvert$. Dotted and dashed vertical lines mark the median and 95th percentile, respectively.}
\label{fig:cp-blind}
\end{figure}